\documentclass[pdflatex,sn-mathphys-ay]{sn-jnl}

\usepackage{amsmath,amssymb, amsfonts}
\usepackage{algorithm}
\usepackage{array}
\usepackage{textcomp}
\usepackage{float}
\usepackage{url}
\usepackage{verbatim}
\usepackage{graphicx}
\usepackage{tabularx}
\usepackage{booktabs}
\usepackage{color, soul}
\usepackage{amsthm} 
\usepackage{bm}
\usepackage{algpseudocode}
\usepackage{subcaption}

\newtheoremstyle{myremkstyle}
{}
{}
{\normalfont}
{}
{\bfseries}
{.}
{.5em}
{}
\theoremstyle{myremkstyle}
\newtheorem{remk}{Remark}

\def\BibTeX{{\rm B\kern-.05em{\sc i\kern-.025em b}\kern-.08em
T\kern-.1667em\lower.7ex\hbox{E}\kern-.125emX}}
\usepackage{xcolor}

\begin{document}

\title[Passive, Active, and Hybrid Mechanisms against Adversarial Clients in Information-Theoretically Private Federated Submodel Learning]{Passive, Active, and Hybrid Mechanisms against Adversarial Clients in Information-Theoretically Private Federated Submodel Learning}

\author*[1]{\fnm{Minchul} \sur{Kim}}\email{mckim@sejong.ac.kr}
\affil*[1]{\orgdiv{Department of Computer Science and Engineering}, \orgname{Sejong University}, \orgaddress{\city{Seoul}, \country{Republic of Korea}}}

\abstract{Information-Theoretically Private Federated Submodel Learning (IT-PFSL) conceals clients' submodel access patterns from each server, but the same symmetry that enables this privacy also amplifies Byzantine damage because one malicious upload can contaminate many submodels in a single round.
The rollback-only passive baseline recovers prior states but does not remove adversarial clients; in the storage-constrained stress setting, it also loses the required clean anchor and terminates before reaching the retained-update target.
Motivated by these protocol-level failures, we develop active and hybrid defenses and compare them with the passive baseline of prior work.
The active mechanism enables clients to verify suspect transitions collaboratively and remove corroborated adversarial clients.
The hybrid mechanism combines low-cost rollback-based detection with trigger-based verification, and can additionally incorporate server-triggered anomaly screening to identify suspicious rollback patterns.
The comparative evaluation of the rollback-only passive baseline and the proposed active and hybrid mechanisms combines a large-scale simulator for completion time, communication load, and client-side temporal leakage with serialized CIFAR-10 experiments reporting downstream accuracy/loss, backdoor attack success rate (ASR), and detector threshold behavior.
In the 10-seed CIFAR-10 sign-flip stress test, no defense, active, and hybrid reach \mbox{$0.1000\pm0.0000$}, $0.5696\pm0.0288$, and $0.5803\pm0.0425$ clean accuracy, respectively. In the model-replacement backdoor stress test, anomaly-aware hybrid keeps final ASR at $0.0036\pm0.0114$; in the representative large-$N_s$ simulator setting it needs $1.023\times$ no-adversary completion time, compared with $1.608\times$ for active and $1.823\times$ for passive.
}

\keywords{Federated Learning, Information theory, Private Information Retrieval, Federated Submodel Learning}

\maketitle

\section{Introduction}
\label{sec:introduction}
Recently, federated learning (FL), a privacy-preserving distributed learning paradigm that leverages decentralized data sources to train machine learning models without transmitting raw data to a central server, has gained significant attention \cite{ref-FL1, ref-FL2}. 
The core mechanism of FL relies on each client (e.g., mobile device) training a model with its local data and then transmitting only model updates (e.g., weights, gradients) to a central server for aggregation \cite{ref-FL3, ref-FL4}. 
This approach inherently enhances data privacy by allowing data to remain where it was generated, leading to its widespread adoption in various domains dealing with sensitive data such as finance, healthcare, and the Internet of Things (IoT) \cite{ref-FL-app1,ref-FL-app2,ref-FL-app3}.

However, traditional FL frameworks face severe scalability challenges when applied to industry-scale models with billions of parameters, such as recommendation systems or natural language processing models. 
Downloading and training such massive models entirely on resource-constrained client devices is impractical in terms of both communication bandwidth and computational capacity. 
To address this issue, federated submodel learning (FSL) has been proposed, where clients download, train, and update only a portion of the full model, specifically the submodel relevant to their local data \cite{ref-FSL1}. 

FSL reduces communication overhead by allowing each client to process only the necessary model parameters, making distributed training of large-scale models practically feasible.
Although FSL improves communication efficiency, it simultaneously creates new privacy leakage risks. 
Servers can infer personal information about clients' local data by observing which submodels clients request and update. 
For instance, in a recommendation system, if a client updates a submodel corresponding to specific product embedding vectors, this is equivalent to revealing the client's interest in those products. 
To prevent such access pattern leakage, information-theoretic privacy, which guarantees privacy even against computationally unbounded adversaries, has been introduced to FSL \cite{ref-PFSL1,ref-PFSL2,ref-PFSL3,ref-PFSL4,ref-PFSL-robust,ref-FSL-comm}. 
This strong privacy constraint is implemented through information-theoretic private information retrieval (IT-PIR) protocols. 
In IT-PIR-based FSL (IT-PFSL), clients download encoded shares of submodels distributed across multiple servers and query their desired submodel such that no individual server can determine the index. 
This mechanism preserves the privacy of clients' submodel access patterns.

However, such robust privacy protection exposes the system to another security threat. 
One fundamental vulnerability of distributed systems is the possibility of Byzantine attacks from adversarial clients \cite{ref-Byz-overview1}. 
Byzantine adversaries can send arbitrary malicious updates to servers with the intent of degrading global model performance or disrupting the learning process \cite{ref-Byz-overview2}. 
The inherent mechanism of IT-PFSL amplifies this Byzantine threat. 
To ensure information-theoretic privacy in IT-PFSL, clients must download and update information corresponding to all submodels to conceal the single submodel index they actually desire \cite{Passive}. 
Consequently, malicious updates transmitted by even a single Byzantine client can simultaneously affect the parameters of all submodels, contaminating the entire model at once. 

This paper proposes a defense framework to manage Byzantine threats in IT-PFSL while preserving information-theoretic server-side access-pattern privacy. 
The rollback-only baseline recovers earlier states but leaves adversarial clients in the system, allowing repeated corruption or delay. Under finite checkpoint storage, it also erases the oldest checkpoint without verifying that a clean anchor remains; a corruption streak spanning the retained window can therefore make recovery unable to reach a clean state. These two structural failure modes motivate corroborated transition verification and adversarial-client removal.

Our primary privacy objective is the server-side access-pattern constraint in Eq.~\eqref{eq:I_constraint}. To limit client-side temporal disclosure during recovery, control-plane information disseminated to clients is aggregated and identity-oblivious, so it does not identify which client trained which submodel in a time round.

Building on this motivation, the proposed framework consists of three mechanisms: passive, active, and hybrid. 
The passive mechanism, based on \cite{Passive}, allows honest clients to request rollbacks to recover to previous clean states upon detecting corruption of their target submodel. 
The active mechanism introduces verification sessions that enable clients to collaboratively identify when malicious updates occurred and remove a corresponding adversarial client. 
Finally, the hybrid mechanism combines low-cost passive rollbacks with trigger-based verification, and can additionally incorporate server-triggered anomaly detection to identify suspicious rollback patterns. 

The proposed mechanisms are compared with the rollback-only passive mechanism in \cite{Passive} through a two-layer evaluation: complementary task-level CIFAR-10 experiments for downstream model behavior, and extensive system-level simulations for runtime, communication, and leakage.

To complement the large-scale simulations, we evaluate the serialized IT-PFSL control plane defined in Section~\ref{sec:system_model} on CIFAR-10 under sign-flip model poisoning and the Bagdasaryan model-replacement backdoor benchmark~\cite{ref-BagdasaryanBackdoor}. Across 10 sign-flip seeds, no defense, active, and hybrid reach $0.1000\pm0.0000$, $0.5696\pm0.0288$, and $0.5803\pm0.0425$ clean accuracy, respectively. In the backdoor evaluation, no defense leaves final ASR $0.3354\pm0.0626$, and storage-constrained passive leaves final ASR $0.7140\pm0.1488$; anomaly-aware hybrid at $\tau=2$ reaches final ASR $0.0036\pm0.0114$ under an attack-specific oracle-informed evaluator. At the system level, in the representative large-$N_s$ setting $(N_s,N_c,C_{TR},N_{cu})=(2000,100,500,50)$ with $N_a/N_c=0.45$, anomaly-aware hybrid requires $1.023\times$ the no-adversary completion time, compared with $1.608\times$ for active and $1.823\times$ for passive.

The main contributions of this paper can be summarized as follows:
\begin{itemize}
\item We design active and hybrid defenses that add corroborated adversarial-client removal to IT-PFSL, combining rollback localization, identity-oblivious pair-verification reports, optional submodel sampling with full-verifier fallback, and server-triggered anomaly screening.
\item We evaluate the framework at two levels: serialized CIFAR-10 experiments measure downstream accuracy/loss, backdoor ASR/lift, attacker removal, detector-threshold behavior, and sampled-verifier integrity; large-scale C simulations measure completion time, communication load, client-visible leakage, detector-error sensitivity, and sampled-verifier cost.

\end{itemize}

\section{Related Work}
\label{sec:related_work}

\subsection{Federated Learning and Federated Submodel Learning}
Since \cite{ref-FL1}, federated learning (FL) has been a core paradigm in distributed machine learning. 
The most fundamental algorithm, Federated Averaging (FedAvg), periodically aggregates model updates from clients by averaging to update the global model \cite{ref-FL1}. However, practical FL environments face two major challenges. 
First, communication efficiency: communication between clients and servers may create a greater bottleneck than computation. 
To address this issue, algorithms like FedProx regulate local updates considering system heterogeneity \cite{ref-FedProx1}, while SCAFFOLD reduces the number of communication rounds by using control variates to correct for "client-drift" caused by data heterogeneity \cite{ref-SCAFFOLD1}. 
Second, statistical heterogeneity: client data is typically non-independently and identically distributed (non-IID), which is a major cause of global model performance degradation and reduced convergence speed \cite{ref-nonIID-survey1}. 
This non-IID problem has been the key motivation for developing advanced optimization algorithms such as FedProx and SCAFFOLD \cite{ref-nonIID-FL-algos}.

The distributed nature of FL systems makes them vulnerable to Byzantine attacks. 
The first defense mechanism is robust aggregation rules that replace the simple averaging of FedAvg, such as Krum/Multi-Krum, Trimmed Mean, and Geometric Median. 
Krum selects the update closest to neighboring updates in Euclidean distance space, adopting what is most likely to be an honest client's update \cite{ref-ByzKrum,Byz-resil}. 
Trimmed Mean sorts values for each parameter dimension, then computes the mean after excluding the top and bottom portions, mitigating the influence of extreme outliers \cite{ref-ByzTrimmedMean1}. 
Geometric Median finds and aggregates at the point that minimizes the sum of Euclidean distances to all client update vectors \cite{ref-ByzGeoMedian1}. 

Recent research has evolved toward actively identifying and removing malicious clients. 
These approaches can be classified into three categories. 
First, clustering-based defenses cluster client updates in parameter space to identify malicious outliers far from the normal client group \cite{ref-Byz-cluster}. 
Second, reputation-based systems track each client's behavior over time to maintain reputation scores, reducing weights or excluding clients exhibiting malicious or uncooperative behavior from the learning process \cite{ref-reputation1, ref-reputation2, ref-reputation3}. 
Third, statistical monitoring applies statistical tests or anomaly detection techniques to update streams to identify and alert on suspicious behavioral patterns \cite{ref-adv-detect1, ref-adv-detect2}. 
These studies aim to secure long-term stability by permanently removing adversaries from the system, aligning with the ideas underlying the active and hybrid mechanisms proposed in this paper.

As mentioned earlier, FSL was proposed by Niu et al. \cite{ref-FSL1} to improve communication efficiency for large-scale models. 
While FSL significantly reduces communication costs by allowing clients to handle only parts of the model, it creates a new problem where access patterns to submodels can leak privacy. 
Early FSL research applied techniques such as differential privacy or secure aggregation to address this issue, but these methods provided only limited privacy protection, failing to prevent servers from inferring which submodels were not selected \cite{ref-FSL1}, in an information-theoretic sense.

\subsection{Private Information Retrieval and its Application to FSL.}
To overcome these limitations, information-theoretic private information retrieval (PIR) has been applied to FSL. 
PIR enables a user to retrieve one item from a database without revealing which item was retrieved \cite{ref-PIR-survey}. 
PIR is divided into computational PIR, which provides computational security in single-server environments, and IT-PIR, which provides information-theoretic security assuming multiple servers \cite{ref-PIR-multi-server, ref-PIR1}. 

IT-PIR and private read-update-write (PRUW) schemes have been applied to FSL to ensure perfect access-pattern privacy by preventing any individual server from determining a client's selection when the client downloads and writes back the desired submodel \cite{ref-PFSL1, ref-PFSL2, ref-PFSL3, ref-PFSL-robust}. 
A useful distinction for the present work is that several information-theoretic private FSL/PRUW formulations are formulated as time-indexed read-update-write cycles rather than as classical synchronous FedAvg rounds. For example, adaptive cross-subspace-alignment read/write (ACSA-RW) considers users that retrieve, locally process, and update a desired submodel one after another while preserving read/write privacy and coded-storage consistency \cite{ref-PFSL2}; PRUW similarly formulates private FSL as a sequence in which, at a given time instance, a user reads the required submodel, computes an update, and writes it back without revealing either the submodel index or update values \cite{ref-PFSL3}. These formulations motivate the sequential read/write control-plane abstraction formalized in Section~\ref{sec:system_model}: each private write is associated with one scheduled update attempt, which allows rollback and verification to be defined over ordered checkpoint transitions. This abstraction does not replace aggregation in ordinary FL; multiple clients may still contribute to the same submodel over a logical training interval.

These IT-PFSL techniques provide strong privacy protection but generally do not address Byzantine updates from adversarial clients.
The rollback-based mechanism in \cite{Passive} mitigates corrupted updates through recovery, but it does not remove adversarial clients from the system.
The present work therefore studies active removal of adversarial clients in IT-PFSL.

Recent adjacent work has continued to enrich the broader federated-learning landscape. On the systems and security side, recent studies have examined secure cross-domain transmission in industrial IoT settings~\cite{ref-zhang-iiot}, prototype-based mitigation of client heterogeneity~\cite{ref-chai-prototype}, personalized FL based on composite feature extractors~\cite{ref-liu-personalized}, and adaptive sample selection in vertical FL~\cite{ref-hu-aiss}. Beyond FL, prototype-learning techniques for cross-domain representation alignment~\cite{ref-pang-face} also illustrate the growing importance of lightweight verification and domain-robust intermediate representations. These studies provide recent context for privacy, heterogeneity, and cross-domain learning, while the present paper focuses on Byzantine mitigation under IT-PFSL privacy constraints.

\subsection{Relation to the rollback-only baseline}
The passive rollback mechanism in~\cite{Passive} is used here as the closest baseline under the same IT-PFSL assumptions. 
Unlike that rollback-only approach, the present work studies when passive recovery is insufficient, develops active and hybrid mechanisms that identify and remove adversarial clients, and analyzes the resulting integrity, communication, and client-visible leakage trade-offs. 
The passive mechanism is therefore retained as the closest comparative baseline; the active/hybrid protocols, detector sensitivity study, CIFAR-10 validation, and expanded scalability analysis are new to this paper.

\begin{table}[t]
\centering
\caption{Notation}

\label{tab:notation}

\begin{tabularx}{\columnwidth}{l X} 
\toprule
\textbf{Parameter} & \textbf{Description} \\
\midrule
$N_c$ & Total number of clients \\
$N_h$ & Number of honest clients \\
$N_a$ & Number of adversarial clients ($N_c = N_h + N_a$) \\
$N_s$ & Total number of submodels \\
$N_{serv}$ & Number of servers (aggregators) \\
$N_{\text{cu}}$ & Target uploads per honest client \\
$\lambda_i$ & Probability that each adversarial client corrupts $i$ submodels in one round; $\sum_i \lambda_i = 1$ \\
$\lvert S \rvert$ & Size of a submodel \\
$\alpha$ & PIR overhead factor \\
$C_d$ & Download throughput \\
$C_u$ & Upload throughput \\
$T_{\text{dec}}$ & Decoding time \\
$T_t$ & Local training time \\
$T_v$ & Per-submodel verification time \\
$C_{TR}$ & Storage limit of each server \\
$B_s$ & Submodel verification budget in the optional sampled verifier ($B_s \le N_s$) \\
$R_s$ & Number of independent sampled-verification trials before full fallback \\
\bottomrule
\end{tabularx}
\end{table}

\section{System model}
\label{sysmod}
\label{sec:system_model}

\begin{figure}[t!]
\centering
\includegraphics[width=\linewidth]{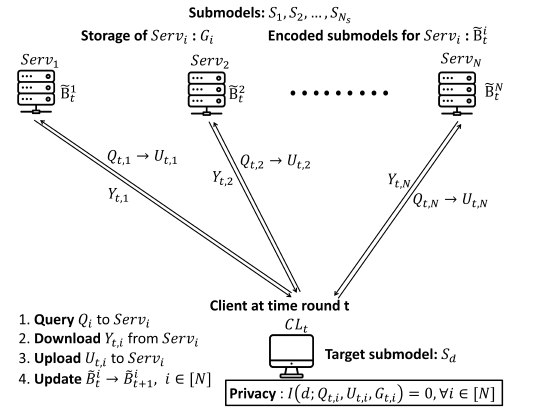}
\caption{\textbf{System model}}
\label{systemmodel}
\end{figure}

The overview of the system model is depicted in Fig.~\ref{systemmodel}, and the notation used throughout the analysis and experiments is summarized in Table~\ref{tab:notation}.
In this work, a typical federated learning framework is considered where the overall learning process consists of multiple time rounds and each time round sequentially consists of download, update, and then upload phases.
There are $N_{serv}$ homogeneous servers that store an identical set of $N_s$ submodels and do not collude or exchange information with one another.
The parameters of the $i$th submodel are denoted by $S_i$ which is assumed to be stored as a $1 \times r$ vector in each server.
That is, we assume that the size of each submodel is identical.
Accordingly, the parameters of all submodels can be aggregated in a matrix $B_t$ in $\mathbb{F}_{q}^{N_s \times r}$, where $t$ denotes the index of current time round.
We simply denote the size of each submodel by $|S|$.
There are also $N_c$ homogeneous clients that collaboratively train one of $N_s$ submodels with their own training data.

Following the information-theoretic private FSL/PRUW literature discussed in Section~\ref{sec:related_work}, we call each scheduled private read-update-write operation a \emph{micro-round}, i.e., one scheduled client reads, locally updates, and writes back its target submodel. We use \emph{macro-round} to denote a logical group of micro-rounds used to compare this sequential control plane with same-anchor synchronous aggregation. In ACSA-RW, users retrieve, locally process, and update desired submodels one after another while preserving the coded storage structure across future users \cite{ref-PFSL2}; in PRUW/FSL, the protocol is likewise stated for a single user at a time instance who privately reads the required submodel and writes the update back \cite{ref-PFSL3}. We adopt the same control-plane abstraction because Byzantine recovery must know which retained checkpoint transition is being tested, rolled back, or used for possible client removal. The resulting serialized IT-PFSL control plane provides ordered accountability, while macro-rounds retain multiple-client aggregation.

Formally, if client $i_t$ is scheduled at micro-round $t$, targets submodel $s(i_t)$, and uploads update $\Delta_{i_t,t}$, then the target-submodel state evolves as
\begin{align}
\label{eq:serialized_update}
B_{t+1}[s] = B_t[s] + \mathbf{1}_{\{s=s(i_t)\}}\Delta_{i_t,t},
\end{align}
while non-target submodels remain unchanged except for the symmetric communication required by IT-PFSL privacy.

This serialization is a fine-grained implementation of aggregation rather than an assumption that only one client can ever contribute to a model. Consider a macro-round in which a set $\mathcal{G}_{\ell,s}$ of clients targeting submodel $s$ compute updates from a common anchor $B_\ell[s]$. The usual same-anchor accumulated update has the form
\begin{align}
\label{eq:macro_aggregate}
B_\ell^{+}[s] = B_\ell[s] + \sum_{i\in\mathcal{G}_{\ell,s}} w_i\Delta_i .
\end{align}
The same endpoint can be obtained by applying the precomputed increments sequentially in any order:
\begin{align}
\label{eq:micro_equiv}
B^{(m+1)}[s] = B^{(m)}[s] + w_{i_m}\Delta_{i_m}, \quad B^{(0)}[s]=B_\ell[s].
\end{align}
Thus, when the updates are computed from the same anchor, the serialized block and the synchronous aggregate have the same endpoint. When clients instead compute from the latest retained checkpoint, the same notation represents asynchronous or sequential stochastic training. In both cases, multiple clients may contribute to the same submodel over time.
The reason for using this serialized control plane is accountability under private read/write. Rollback and verification operate on checkpoint transitions, so the protocol must preserve an ordered history of private writes without revealing the target submodel to the servers. A deployment may still group many micro-rounds into a logical macro-round and release only macro-level, identity-oblivious control-plane outcomes. The present paper studies this sequential IT-PFSL control plane, and Section~\ref{sec:numerical} reports its task-level and system-level performance.

Among $N_c$ clients, we assume that there are $N_h$ honest clients and $N_a$ adversarial clients, and that $N_h>N_a$.
The mechanisms assume an honest majority; regimes with $N_a\geq N_h$ are outside the system model.
The adversarial clients aim to hinder the federated learning process by updating corrupted parameters of some submodels, or just by deliberately procrastinating until a timeout, which is necessary to prevent infinite delays, when they are assigned to each time round. 
Specifically, we assume that each adversarial client determines whether to corrupt the submodels and which submodels to corrupt according to a probability distribution $\lambda$, parameters where $\lambda_i (i\in [0:N_s])$ denotes the probability that each adversarial client corrupts $i$ submodels.
We also assume that, even for the same adversarial client, the number and the indices of corrupted submodels are independently determined by the adversarial client at each assigned time round.

In the large-scale simulator, the corruption-count distribution $\lambda$ is used as an abstract Byzantine-event model rather than as a data-generating poisoning model. An adversarial client may corrupt one or more submodel states according to $\lambda$, or may avoid corruption in a given round and return the replicated parameters downloaded at the beginning of the round, thereby delaying progress without creating an immediately detectable corrupted transition. This abstraction is used to stress protocol-level quantities such as completion time, communication load, rollback depth, and client-side temporal leakage at large scale. The protocol-level mechanisms themselves are stated for arbitrary Byzantine uploads that can be exposed through the verification substrate defined in Section~\ref{sec:methodology}.

In federated submodel learning, information-theoretic privacy implies that the servers should not identify which submodel is trained by each client, although each client downloads the submodel parameters of the previous time round from the servers and uploads the updated parameters of its target submodel to the servers.
Therefore, the submodel parameters stored in the servers should be encoded for ensuring the privacy.
That is, the aforementioned submodel matrix $B_t$ is encoded into $\tilde{B}_t^i \in \mathbb{F}_q^{N_s \times r}$ and stored into the $i$th server, or $Serv_i$.
Specifically, if we assume that the client's target submodel is $S_d$, the mutual information between the index $d$ of the target submodel and the information that each server $Serv_i$ holds should be zero, which can be expressed as follows:

\begin{align}
\label{eq:I_constraint}
I(d;Q_{i}, U_{i}, G_i)=0, \forall i \in [1:N_{serv}],
\end{align}
where $Q_i$, $U_i$, and $G_i$ denote the queries and uploaded data that $Serv_i$ receive from the clients throughout the federated learning process, and storage of $Serv_i$ across overall time rounds, respectively.

A scheme that enables a client to download a submodel while ensuring this privacy constraint is termed as a private information retrieval (PIR) scheme.
We denote the download overhead of an arbitrary PIR scheme by a multiplicative factor $\alpha$.
That is, for each client to privately download a specific submodel, the amount of download should be $\alpha|S|$, where $\alpha \geq 0$.
In the following description, we assume an arbitrary PIR scheme is used whose overhead factor is given by $\alpha$.

We denote the download and upload speed by $C_d$ and $C_u$, respectively.
Therefore, the time durations for downloading and uploading are given by $\alpha|S|/C_d$ and $N_{serv}N_s|S|/C_u$, respectively.
It should be noted that each client should symmetrically upload for every submodel for ensuring the privacy.
The time durations for local training and decoding the encoded parameters from the servers after downloading are denoted by $T_{t}$ and $T_{dec}$, respectively.
As a result, the time duration for an honest client to finish each time round without any effect by adversarial clients is denoted by $T_{normal}$, which is given by as follows: 
\begin{align}
\label{eq:T_normal}
T_{normal} = \frac{\alpha|S|}{C_d} + T_{dec} + {T_t} + \frac{N_{serv}N_s|S|}{C_u}.
\end{align}
We assume that simultaneous download of every client with the speed of $C_d$ is available due to the server's communication capability, whereas the client should sequentially upload to each server with the speed of $C_u$ in the upload phase of each time round. 

The overall federated learning process finishes after all of the honest clients finish a certain number of updates.
We assume that every client can accumulate $N_{cu}$ updates at most, and the client quits the process after $N_{cu}$ updates.
That is, if all of $N_c$ clients are honest, the learning process finishes after $N_{cu}\times N_c$ time rounds.
However, since there are only $N_h$ honest clients, the number of valid updates to finish is given by $N_{cu}\times N_h$, whereas the number of time rounds required for $N_{cu}\times N_h$ valid updates to be accumulated is usually larger than $N_{cu}\times N_h$ due to corrupted updates or deliberate time delay caused by the adversarial clients.
Note that if an adversarial client does not corrupt any submodel according to the probability distribution $\lambda$ in a specific time round, it avoids detection and subsequent removal in that time round and just results in time delay $T_{normal}$.
Moreover, even if the adversarial client decided to corrupt the submodels according to $\lambda$, detecting which of the corrupted submodels are corrupted and identifying the corresponding adversarial clients may succeed upon the corruption or be delayed until the end of the learning process, thus implying that the multiple time rounds can be wasted due to a coarse detection mechanism, which is to be explained in the later section.

\begin{remk}
\label{remk1}
For analytical clarity, the large-scale simulator uses a baseline adversary whose corrupted updates are detectable with a small verification minibatch. This restricted assumption isolates protocol completion time, communication, and leakage from detector-model uncertainty. Byzantine clients with valid data can instead craft subtle updates that resemble benign training behavior~\cite{ref-Byz-overview1}. The CIFAR-10 experiments in Section~\ref{subsec:realdata_cifar} extend the evaluation to real training data and a model-replacement backdoor under fixed attack and detector settings. Updates that are statistically indistinguishable from honest behavior under the available verification observations remain outside the detectable attack class.

\end{remk}

\begin{remk}
\label{remk2}
The aforementioned condition on the number of valid updates for finishing the overall learning process may cause some inefficiency.
For example, several honest clients may target an identical submodel, forming a client group.
Then the target submodel chosen by the client group may converge before all of each group member accumulates $N_{cu}$ updates, which is inefficient after the convergence.
However, if group members notify the servers after the convergence of the target submodel so that they quit the federated learning process, the servers can identify that the quitting clients have the same target submodel, which violates the privacy, although the identification does not directly violate the privacy constraint in Eq.~\eqref{eq:I_constraint}.
That is, if the servers can group some clients who share the identical target submodel, privacy leakage of one group member means the privacy leakage of the entire group, which is more vulnerable to privacy leakage.
As a result, in spite of its potential inefficiency in the learning process, the condition on the number of valid updates for finishing the overall learning process should be $N_{cu}\times N_h$.
\end{remk}

\section{Threat model}
\label{threat_model}

\subsection{System and trust assumptions}
We consider the IT-PFSL setting described in Section~\ref{sec:system_model}, where $N_{\mathrm{serv}}$ homogeneous servers store an encoded representation of $N_s$ submodels and do not collude with each other. In each time round, exactly one client is assigned to download, locally update, and upload model parameters, in a Round Robin manner.
Servers are assumed to be protocol-following but curious: they correctly answer client queries and store the prescribed encoded states, while attempting to infer a client's target submodel from any observable information.

\subsection{Privacy adversary and privacy goal}
A curious server observes the PIR queries it receives, the symmetric uploads, and its stored states across rounds. Our privacy goal is information-theoretic target-index access-pattern privacy for that primitive-level view: for every server, $I(d;Q_i,U_i,G_i)=0$ (Eq.~\eqref{eq:I_constraint}), where $Q_i$, $U_i$, and $G_i$ are respectively the server-observed PIR query, symmetric upload, and stored state.
To maintain this constraint, clients symmetrically interact with (and upload for) all submodels, preventing the server from learning which submodel is actually trained. The equation does not cover task-dependent verification-session initiation, message count, rollback depth, timing, schedule length, or removal/verification control flow; these channels are neither padded/oblivious here nor given an end-to-end information-theoretic privacy proof.

\subsection{Byzantine client adversary}
Among $N_c$ clients, $N_a$ clients can be adversarial and perform Byzantine behavior, with the assumption $N_h > N_a$.
When scheduled, an adversarial client aims to hinder learning by
(i) model corruption: uploading arbitrary (potentially inconsistent) parameters that corrupt a subset of submodels in the current round, and/or
(ii) availability attacks: intentionally delaying the round (e.g., procrastinating until timeout).
Following the system model, we parameterize the adversary's per-round corruption by a distribution $\lambda$, where $\lambda_i$ denotes the probability of corrupting $i$ submodels in one round. The specific indices and the number of corrupted submodels may vary across rounds.

\subsection{Verification and rollback abuse}
\label{subsec:verification_abuse}
We also consider that malicious clients may attempt to increase system overhead by repeatedly triggering verification sessions or requesting rollbacks. 
At the protocol level, a client alarm is corroborated only when identity-oblivious majority reports identify a corrupted round or a worsened adjacent transition; the servers neither receive nor compare target-submodel indices. An uncorroborated alarm increments only a failed-alarm counter, and a server-detector false alarm changes neither the client set nor the model state. The task-level single-validator evaluator in Section~\ref{subsec:task_cifar} additionally uses plaintext same-target metadata and a non-improvement heuristic. Near convergence, an adversarially timed trigger can therefore nominate a small benign same-target update for removal when expulsion is enabled; the fixed attack schedules do not exercise this abuse path.
\subsection{Security objectives}
Our framework targets the following objectives simultaneously.
(1) \textbf{Access-pattern privacy}: preserve the information-theoretic privacy constraint (Eq.~\eqref{eq:I_constraint}) throughout defense operations;
(2) \textbf{Integrity}: ensure honest clients can recover a clean submodel state and that corrupted rounds can be identified; further, in active/hybrid mechanisms, identify and remove adversarial clients responsible for corruption;
(3) \textbf{Availability}: prevent unbounded delays by enforcing timeouts/limits and reducing wasted rounds due to repeated corruption or false triggers.

\subsection{Client-to-client visibility and anonymity}

Our privacy requirement in Eq.~\eqref{eq:I_constraint} focuses on preventing \emph{servers} from identifying a client's target submodel index.
In addition, we assume that clients do not have direct communication channels with other clients and do not observe other clients' protocol messages (e.g., rollback requests or verification triggers).

Client scheduling (e.g., Round Robin assignment) and any control-plane outcomes (e.g., whether a round is judged \texttt{clean}/\texttt{corrupted} in verification) are handled by the servers; any information that may be disseminated to clients is assumed to be aggregated and identity-oblivious. 
Therefore, while servers can maintain authenticated client identities for scheduling and client removal, an individual client cannot learn which other client trained which submodel at any time round.

\subsection{Out-of-scope}
The system model excludes (i) colluding servers, (ii) regimes with $N_a \ge N_h$, (iii) updates that are statistically indistinguishable from honest behavior under the verifier observations, (iv) Sybil attacks and identity spoofing, and (v) side channels beyond the explicitly modeled rollback and verification exposure.

\section{Methodology}
\label{sec:methodology}

In this section, we describe the passive, active, and hybrid defenses against adversarial clients that corrupt submodels or delay the learning process. We first state the verification substrate used by the active and hybrid mechanisms. The passive and active mechanisms are named according to whether adversarial clients are bypassed through rollback (passive) or identified and removed after corroboration under an allow-expulsion policy (active). The hybrid mechanism combines passive rollback localization with active corroboration and removal. All clients in a run follow the same defense mechanism.

\subsection{Verification substrate and protocol-level assumption}
The active and hybrid mechanisms require two kinds of verification data for client $i$: (i) a private local validation set $V^{\mathrm{loc}}_i$ for its target submodel $s(i)$ and (ii) a shared reference minibatch $V^{\mathrm{ref}}_s$ for every submodel $s\in\{1,\ldots,N_s\}$. The local set drives \textsc{DetectCorruption}, whereas the shared reference batches drive \textsc{VerifyRound} and \textsc{VerifyPair}. These data are distributed when a client joins and reused throughout the run. Consequently, each verifier receives labeled reference data for all submodels and accesses the verified submodel parameters in plaintext. Identity-oblivious reporting hides the client--submodel association in disseminated control-plane outcomes, while the reference-data and model-parameter exposure remains visible to the participating verifier.

For client $i$ at checkpoint $k$, the local validation loss and accuracy on its own target submodel are
\begin{align}
L^{(k)}_{i,\mathrm{loc}} &= \frac{1}{|V^{\mathrm{loc}}_i|}\sum_{(x,y)\in V^{\mathrm{loc}}_i} \ell(f^{\theta^{(k)}}_{s(i)}(x),y), \\
A^{(k)}_{i,\mathrm{loc}} &= \frac{1}{|V^{\mathrm{loc}}_i|}\sum_{(x,y)\in V^{\mathrm{loc}}_i} \mathbf{1}\{\hat{y}^{\theta^{(k)}}_{s(i)}(x)=y\}.
\end{align}
Let $(\bar L_i,\bar A_i)$ denote the client's most recent retained clean anchor metrics. In the task-level implementation, \textsc{DetectCorruption} returns one when
\begin{align}
L^{(k)}_{i,\mathrm{loc}} > (1+\rho_L)\bar L_i \quad\text{or}\quad A^{(k)}_{i,\mathrm{loc}} < \bar A_i-\delta_A,
\end{align}
with $\rho_L=0.20$ and $\delta_A=0.10$. After a retained clean upload, or after anchor refresh following a rollback, $(\bar L_i,\bar A_i)$ is reset to the current local metrics.

For each submodel $s$, the shared-reference verification loss at checkpoint $k$ is
\begin{align}
L^{(k)}_{s,\mathrm{ref}} = \frac{1}{|V^{\mathrm{ref}}_s|}\sum_{(x,y)\in V^{\mathrm{ref}}_s} \ell(f^{\theta^{(k)}}_s(x),y).
\end{align}
The active mechanism uses these shared-reference batches in \textsc{VerifyRound} to determine whether a checkpoint is corrupted. The hybrid mechanism uses them in \textsc{VerifyPair} to compare adjacent checkpoints and count how many submodels worsened across the pair. Protocol-level expulsion depends only on the identity-oblivious majority increase/no-increase report; the servers neither receive nor compare target-submodel indices. Each local verifier observes the per-submodel result, but its binary report omits the corrupted submodel index. Section~\ref{sec:numerical} instantiates these verification signals in the CIFAR-10 experiments and the large-scale protocol simulations.

Checkpoint~0 denotes the initial bank state. In a sequential history, checkpoint $j$ is the post-update state of its mapped physical round, and the transition that created it is $j-1\to j$. The task-level \textsc{VerifyPair}$(j)$ compares adjacent checkpoint states $j$ and $j+1$, so the candidate culprit is the client mapped to checkpoint $j+1$. Explicit bidirectional mappings preserve the distinction between checkpoint indices and physical round numbers after rollback or target-scoped history repair.

The protocol variable $t_{\mathrm{clean}}$ is the most recent globally anchored clean checkpoint and the lower bound for rollback. A triggering client's reverse search may find an earlier checkpoint that is clean for its target submodel; this local anchor identifies the adjacent pair for corroboration, while $t_{\mathrm{clean}}$ remains the global rollback bound. Following a corroborated corrupted transition, \textsc{RestoreAndRepair} restores the configured full-bank or target-only clean state, preserves unrelated-submodel history under target-scoped repair, updates affected history and checkpoint mappings, corrects retained-upload accounting, and restores verification random-number-generator state so verification does not perturb training streams.

In Algorithms~\ref{alg:active_mechanism} and~\ref{alg:hybrid}, $t$ indexes post-upload checkpoints and advances only after \textsc{TrainAndUpload}; a verification-only branch consumes time and communication but leaves $t$ unchanged, so the same logical update slot is retried after \textsc{RoundRobin} is recomputed over the current active set.

\subsection{Passive mechanism}
The passive mechanism is based on the mechanism introduced in the previous work \cite{Passive}.
In the passive mechanism, when each honest client is allocated to the time round, it downloads the encoded parameters of its target submodel across the servers and then decodes the downloaded data into submodel parameters.
If the honest client decides that these parameters are corrupted by an adversarial client in the previous time rounds, it sends a rollback request to each server so that the client can access the encoded parameters of the previous time round.
If the client obtains an uncorrupted submodel with a single rollback, it proceeds to the subsequent update and upload phases.
The client can sequentially send multiple rollback requests until it obtains uncorrupted submodel parameters.
Since each rollback requested by each client causes latency, storage overhead, and potential privacy leakage to the clients, the number of rollbacks allowed for each client in each time round can be managed.
Accordingly, the clients are allocated to each time round in a Round Robin manner.
With this client scheduling, it is natural that the number of rollbacks allowed for each client in each time round is limited to $N_c$.
If there should be more stringent limit on the number of allowed rollbacks due to storage constraint of each server, the honest client may not obtain the uncorrupted submodel parameters even after the client reaches its rollback limit.
Then the client terminates the current time round without the update and subsequent upload.
We denote the storage limit for each server by $C_{TR}$ implying that each server can store the parameters of all the submodels across at most $C_{TR}$ time rounds.
When the storage of each server becomes saturated after $C_{TR}$ time rounds, the oldest time round stored is erased due to the storage limit.

When a time round terminates without local training and upload, the time taken for that time round differs from $T_{normal}$, which was given in Eq.~\eqref{eq:T_normal}, and is denoted by:

\begin{align}
\label{eq:T_term}
T_{term} = \frac{\alpha|S|}{C_d} + T_{dec}.
\end{align}
With this passive mechanism, it is possible that no more valid updates are available due to the relatively stringent storage limit at the servers compared to the number of adversarial clients.
Therefore, for the passive mechanism, there should be a timeout for the overall federated learning process implying that the learning process failed.
Note that this timeout for the overall federated learning process differs from the timeout for each client and each time round, which has been previously explained in the system model.

\begin{remk}
\label{remk3}
Rollback-based recovery can leak temporal information to the \emph{requesting client} even when no client-to-client eavesdropping is possible.
Specifically, because a client may sequentially roll back across prior time rounds until it finds an uncorrupted checkpoint, the observed rollback depth implicitly reveals (i) when the target submodel was most recently in a clean/usable state and (ii) how long the submodel has remained corrupted since then.
Repeated over multiple allocations of the same client, this enables reconstruction of a coarse clean/corrupted timeline for the target submodel, i.e., a form of time tracking of \emph{valid update availability}.
This temporal leakage does not contradict Eq.~\eqref{eq:I_constraint}, which constrains what each \emph{server} can learn about the target index.
However, it may become a privacy concern under stronger visibility assumptions where clients can observe global scheduling metadata or correlate time-round indices with persistent participant identities.
In such a setting, time tracking of a submodel's last clean checkpoint could be combined with public round-to-client mappings to infer which participant rounds likely produced the most recent valid update (or first introduced corruption) for that submodel.
Mitigating this leakage while preserving IT-privacy involves trade-offs.
Possible countermeasures include: (a) hiding absolute time-round indices from clients by using opaque version tokens, (b) restricting rollback to the latest anchored clean checkpoint rather than allowing arbitrary step-by-step traversal, and/or (c) enforcing stricter rollback limits.
These measures can reduce client-side time tracking but may increase communication/latency overhead or reduce recovery success probability under tight storage constraints.
\end{remk}

\subsection{Active mechanism}
In the active mechanism, each client can request a verification session so that a corrupted transition can be detected and a corroborated culprit can be removed when the configured allow-expulsion policy permits it.
In the verification session, every client verifies whether each submodel in each time round is corrupted by the adversarial clients, thus implying that every client should have verification data for every submodel.
We assume that verifying a single submodel is available with a minibatch of the submodel and each client downloads every minibatch for every submodel when joining the federated learning process, from the servers.
In the task-level experiments, each submodel is verified with the 127-example shared-reference minibatch specified in Section~\ref{subsec:task_cifar}. 
Furthermore, since every client is exclusively allocated to each time round, the unallocated clients can simultaneously download remaining minibatches after joining the federated learning process.
Accordingly, we assume that the communication overhead for downloading minibatches of all the submodels is negligible.
The time taken for verifying a single submodel with its corresponding minibatch is denoted by $T_v$.
Each client can trigger a verification session upon detecting the corruption of its target submodel for the current time round.
Therefore, the time duration between the beginning of the time round and triggering of a verification session at the same time round equals to $T_{term}$, which is previously defined.

For example, let us assume that the verification session is triggered at time round $TR_k$.
At first, the parameters of every submodel in $TR_k$ are verified by every client, where the order of verifying each submodel is randomly chosen by each client.
When each client finds a corrupted submodel, it terminates the verification and notifies the servers that there is a corrupted submodel in $TR_k$, or that the time round $TR_k$ is corrupted.
On the other hand, if the client cannot find any corrupted submodel after verifying every submodel, the client notifies the servers that the time round $TR_k$ is clean.
Note that to ensure the privacy, the notification by each client simply implies whether each time round is corrupted or not, concealing which submodel is corrupted.

After aggregating the notifications from every client, the servers decide whether the time round $TR_k$ is corrupted.
If $TR_k$ is decided to be uncorrupted, the servers only record a failed-trigger counter and do not remove the triggering client.
On the other hand, if $TR_k$ is decided to be corrupted, the verification process rolls back to the previous time round $TR_{k-1}$.
This rollback of verification continues until the participants find the exact time round from where the corruption originates.
That is, for $l<k$, if $TR_l$ is firstly decided to be clean after consecutively verifying the corrupted time rounds $TR_{[l+1:k]}$, the transition from post-update checkpoint $l$ to checkpoint $l+1$ is corroborated. The client mapped to checkpoint $l+1$ is removed only when the allow-expulsion policy permits it, after which \textsc{RestoreAndRepair} restores the clean state and repairs the affected history and accounting.
This decision rule uses the honest-majority verifier assumption: accurate verification reports outnumber adversarial reports in each session, and the majority outcome identifies the corroborated transition.
We also assume that each client pipelines the process of verifying each submodel.
In other words, upon downloading and decoding the first submodel, each client starts verifying the downloaded submodel with the corresponding minibatch, while downloading and decoding the subsequent submodels.
Since the order of submodels for verification is randomly determined by each client in each verification session, the time taken for each client to decide that the time round is corrupted is also randomly determined, whereas the time taken to decide that the time round is clean, which is denoted by $T_{vt}$, is a fixed value given as follows:
\begin{align}
\label{eq:T_vt}
T_{vt} = \frac{|S|}{C_d} + T_{dec} + T_v + (N_s-1)max(\frac{|S|}{C_d}, T_{dec}, T_v).
\end{align}
Note that the above equation of $T_{vt}$ is based on the assumption of pipelining.

If there is storage limit $C_{TR}$ in each server, there should be an additional verification session for anchoring a clean time round as the oldest time round, when the storage saturates.
That is, in the active mechanism, it should be guaranteed that the oldest time round stored in each server has no corrupted submodel, contrary to the passive mechanism where the oldest time round is simply erased, since the verification is unavailable in the passive mechanism.
It is obvious that this additional verification session periodically repeats for every $C_{TR}$ rounds without triggering by any client.
We term this verification session as periodic verification, whereas the aforementioned verification is termed as client-triggered verification.
The overall process of the periodic verification is identical to that of the client-triggered verification session.
That is, from the newest time round, the session rolls back to the previous time rounds, until the clear time round is detected and anchored as the first time round of the next $C_{TR}$ time rounds.
Note that if the client-triggered verification session is held before the periodic session, the clear time round identified through client-triggered verification is also anchored.
The overall procedure of the active mechanism is structured in Algorithm~\ref{alg:active_mechanism}.

\begin{algorithm*}[!t]
\caption{Active Mechanism}
\label{alg:active_mechanism}
\begin{algorithmic}[1]
\Require $N_c, N_h, N_{cu}, C_{TR}$; initial round $t \gets 1$
\State $\mathcal{C}_{active} \gets \{1,\dots,N_c\}$; \quad $t_{\text{clean}} \gets 0$
\While{$\textsc{ValidUpdates} < N_{cu}\cdot N_h$}
\State $C_t \gets \textsc{RoundRobin}(t,\mathcal{C}_{active})$
\State $x \gets \textsc{DownloadTarget}(C_t, t-1)$
\If{$\textsc{DetectCorruption}(C_t,x)$}
\State $(\mathcal{C}_{active}, t_{\text{clean}}) \gets \Call{VerificationSession}{t-1,\, C_t,\, \mathcal{C}_{active},\, t_{\text{clean}}}$
\Else
\State \textsc{TrainAndUpload}$(C_t)$
\State $t \gets t+1$
\EndIf
\If{$t - t_{\text{clean}} = C_{TR}$}
\State $(\mathcal{C}_{active}, t_{\text{clean}}) \gets \Call{VerificationSession}{t-1,\, \bot,\, \mathcal{C}_{active},\, t_{\text{clean}}}$ \Comment{\small $\bot$ means NULL}
\EndIf
\EndWhile

\Statex
\Function{VerificationSession}{$k_{\text{start}},\, C_{\text{trig}},\, \mathcal{C}_{active},\, t_{\text{clean}}$}
\State $b_{\mathrm{corr}} \gets \texttt{false}$
\For{$k \gets k_{\text{start}}$ \textbf{downto} $t_{\text{clean}}$}
\State \Comment{\small each client returns $\in\{\texttt{clean},\texttt{corrupted}\}$ for round $k$}
\State $\{v_i\}_{i\in\mathcal{C}_{active}} \gets \textsc{VerifyRound}(k,\mathcal{C}_{active})$
\State $s_k \gets \textsc{MajorityVote}(\{v_i\})$ \Comment{\small $s_k\in\{\texttt{clean},\texttt{corrupted}\}$}
\If{$s_k=\texttt{corrupted}$}
\State $b_{\mathrm{corr}} \gets \texttt{true}$
\Else
\If{$b_{\mathrm{corr}}=\texttt{false}$}
\If{$C_{\text{trig}}\neq \bot$}
\State \textsc{RecordFailedTrigger}$(C_{\text{trig}})$ \Comment{\small counter only; no immediate removal}
\EndIf
\Else
\State $C^{\star} \gets \textsc{ClientOfCheckpoint}(k+1,\texttt{checkpoint\_to\_round})$
\If{$\textsc{AllowExpulsion}(C^{\star})$}
\State $\mathcal{C}_{active} \gets \mathcal{C}_{active}\setminus\{C^{\star}\}$
\EndIf
\State \textsc{RestoreAndRepair}$(k,k+1,\textsc{ConfiguredScope})$
\EndIf
\State $t_{\text{clean}} \gets k$
\State \textbf{return} $(\mathcal{C}_{active}, t_{\text{clean}})$
\EndIf
\EndFor
\State \textbf{return} $(\mathcal{C}_{active}, t_{\text{clean}})$
\EndFunction
\end{algorithmic}
\end{algorithm*}

\begin{remk}
\label{remk4}
It is possible that there can be more adversarial clients between the time rounds $TR_k$ and $TR_{l+2}$.
Moreover, the actual adversarial client who corrupted the submodel that triggered the verification session from $TR_k$ may be allocated between $TR_k$ and $TR_{l+2}$, rather than $TR_{l+1}$.
After corroboration, the mechanism designates the client mapped to checkpoint $l+1$ and removes that client when expulsion is allowed. Other adversarial clients in the interval remain subject to later detection.
This is because the notification format of verification session is an on/off flag, which is required for ensuring the clients' privacy against the servers.
\end{remk}

\begin{remk}
\label{remk5}
While Eq.~\eqref{eq:I_constraint} guarantees information-theoretic access-pattern privacy \emph{against servers}, the rollback procedure in the passive mechanism and verification procedure in the active mechanism may induce a distinct \emph{client-side} temporal side channel.
In the passive mechanism, such leakage is primarily local: a client only observes the rollback depth for its own target submodel when it is scheduled, which reveals coarse timing information such as the most recent usable (clean) checkpoint and the length of the recent corrupted streak for that submodel.

In contrast, the active mechanism can amplify this temporal leakage in certain regimes.
Because verification sessions require participation from all clients and entail checking all submodels in the relevant time rounds, the resulting ``how far back the system must go until a clean round is found'' signal becomes shared across participants and can occur repeatedly until the corruption source is localized.
Even if clients do not know other clients' identities, such repeated, system-wide verification can disclose a more precise and more frequently refreshed timeline of when valid updates were last available (and when corruption likely began) at the level of time rounds or anonymous scheduling slots.
Accordingly, active verification may present a stronger client-side temporal leakage channel than passive rollback, motivating identity-oblivious control-plane signaling and careful design of rollback/verification limits.
\end{remk}

\subsection{Hybrid mechanism}

As explained in Remarks~\ref{remk3} and~\ref{remk5}, the protocol minimizes verification sessions and rollbacks to reduce potential privacy leakage to clients while preserving privacy against the servers.
In particular, the number of verification sessions should be primarily reduced since they expose more temporal information than rollbacks.
Accordingly, we propose a hybrid scheme that can efficiently combine the aforementioned passive and active mechanisms.
In the hybrid mechanism, each client should exclusively track and detect the time round from where the corruption of the client's target submodel originates and then a verification session starts at the time round detected by the client, not at the current time round where the client is allocated.
For example, let us assume that a client $CL_i$ who is allocated in a time round $TR_k$ detects a corrupted target submodel.
Rather than triggering a verification session at $TR_k$, $CL_i$ rolls back through checkpoints until finding a checkpoint $j<k$ that is clean for its target submodel. This local anchor identifies the pair $(j,j+1)$, while the globally anchored $t_{\mathrm{clean}}$ remains the rollback lower bound.
Then the client $CL_i$ triggers a verification session on the two consecutive time rounds $TR_j$ and $TR_{j+1}$.
The process of verification in the hybrid mechanism slightly differs from that of the active mechanism where each client decides whether there is any corrupted submodel or not. 
In the hybrid mechanism, the clients count and compare the number of corrupted submodels of two time rounds and decide whether the number of corrupted submodels increases at the subsequent time round $TR_{j+1}$.
If the verified adjacent transition is corroborated and the allow-expulsion policy permits removal, the client mapped to checkpoint $j+1$ is removed and \textsc{RestoreAndRepair} is applied.
Removal and repair occur after corroboration. An uncorroborated client trigger updates the failed-trigger count, and a server-triggered false positive leaves the client set and model state unchanged.
If \textsc{FindFirstClean} reaches $R_{\max}$ before finding a clean checkpoint, the hybrid mechanism invokes a full \textsc{VerificationSession} with the original triggering client. The existing session logic either corroborates a corrupted round or increments that client's failed-trigger counter when the searched checkpoint is clean, so cap exhaustion is not a counter-free escalation path. If the search returns $r=0$, no predecessor transition is available for pair verification and the alarm is recorded as a failed trigger.

With a storage limit $C_{TR}$ for each server, the periodic verification is necessary, in addition to the client-triggered verification, as explained in the active mechanism.
Since the purpose of the periodic verification is to anchor a clean time round as a starting point of the next $C_{TR}$ time rounds, the process of verification is identical to that of the active mechanism.

To delay the process, an adversarial client would deliberately request rollbacks, similar to the passive mechanism.
Accordingly, the patterns of requesting rollbacks by honest clients and adversarial clients may differ and be identified by the servers.
Based on an anomaly detection technique, a server that identifies a suspicious scheduled client can trigger a verification session for the corresponding time round; the verification process is identical to the client-triggered verification process in the hybrid mechanism. 
We denote these additional verification sessions as server-triggered verification sessions.
For the analytical simulations, we consider an ideal anomaly detector and report the resulting performance as a lower-bound runtime scenario for server-triggered verification. 
This idealized abstraction isolates the protocol-level benefit of early removal from the design of a particular detector.

For the real-data experiments in Section~\ref{subsec:realdata_cifar}, we additionally instantiate a practical score-based detector rather than assuming ideal detection. 
The detector maintains a history of update norms at clean anchor rounds and assigns a suspicion score
\begin{align}
\label{eq:detector_score}
\mathrm{score}_t &= \mathbf{1}\{\|\Delta_t\|_2 > Q_3 + \kappa\,\mathrm{IQR}\}
+ \mathbf{1}\{L_t-L_{\mathrm{anc}} \ge \eta_L\} \\
&\quad + \mathbf{1}\{A_{\mathrm{anc}}-A_t \ge \eta_A\} \notag\\
&\quad + \mathbf{1}\{\text{recent suspicious history}\},
\end{align}
where $\Delta_t$ is the candidate update, $Q_3$ and IQR are computed from recent clean-anchor update norms, $L_t$ is semantic backdoor lift, and $A_t$ is clean accuracy. The four Boolean terms are respectively a norm-IQR outlier, a lift jump, a clean-accuracy drop, and repeated suspicious history; $\tau$ is the integer threshold applied to their sum. 
The CIFAR-10 backdoor experiments use $\kappa=2.5$, a minimum history of four clean updates, $\eta_L=0.03$, and $\eta_A=0.05$. The score is computed offline on plaintext tensors using target label 2, the fixed trigger images, and a clean anchor, making this an attack-specific oracle-informed evaluator.
The overall procedure of the hybrid mechanism and the client-identification logic are depicted in Algorithm~\ref{alg:hybrid}. 
Algorithm~\ref{alg:hybrid} shows the conservative full-verifier baseline; in the optional submodel-sampled mode described below, the call to \textsc{VerifyPair} in \textsc{HybridVerification} is replaced by a sample-then-fallback pair verifier that first checks $B_s<N_s$ sampled submodels for $R_s$ trials and then invokes the original full \textsc{VerifyPair} whenever the sampled stage is inconclusive.

\begin{algorithm*}[!t]
\caption{Hybrid Mechanism}
\label{alg:hybrid}
\resizebox{\textwidth}{!}{%
\begin{minipage}{1.40\textwidth}
\begin{algorithmic}[1]
\Require $N_c, N_h, N_{cu}, C_{TR}$; initial round $t \gets 1$
\State $\mathcal{C}_{active} \gets \{1,\dots,N_c\}$; \quad $t_{\text{clean}} \gets 0$
\State $R_{\max} \gets \min\{N_c,\, C_{TR}\}$ \Comment{\small rollback bound per allocation (can be tightened)}
\State $\forall i\in\{1,\dots,N_c\}$: $\textsc{RollbackCount}_i \gets 0$ \Comment{\small for server-side anomaly detection (optional)}
\While{$\textsc{ValidUpdates} < N_{cu}\cdot N_h$}
\State $C_t \gets \textsc{RoundRobin}(t,\mathcal{C}_{active})$
\State $x \gets \textsc{DownloadTarget}(C_t, t-1)$
\If{$\textsc{DetectCorruption}(C_t,x)$}
\State $(j, r, b_{\mathrm{found}}) \gets \Call{FindFirstClean}{C_t,\, t-1,\, t_{\text{clean}},\, R_{\max}}$
\State $\textsc{RollbackCount}_{C_t} \gets \textsc{RollbackCount}_{C_t} + r$
\If{$r=0$}
\State \textsc{RecordFailedTrigger}$(C_t)$
\ElsIf{$b_{\mathrm{found}}=\texttt{true}$}
\State $\mathcal{C}_{active} \gets \Call{HybridVerification}{j,\, C_t,\, \mathcal{C}_{active}}$
\Else
\State $(\mathcal{C}_{active}, t_{\text{clean}}) \gets
\Call{VerificationSession}{t-1,\, C_t,\, \mathcal{C}_{active},\, t_{\text{clean}}}$
\EndIf
\Else
\State \textsc{TrainAndUpload}$(C_t)$
\State $t \gets t+1$
\EndIf
\If{$t - t_{\text{clean}} = C_{TR}$}
\State $(\mathcal{C}_{active}, t_{\text{clean}}) \gets
\Call{VerificationSession}{t-1,\, \bot,\, \mathcal{C}_{active},\, t_{\text{clean}}}$
\EndIf
\If{$\textsc{ServerAnomalyTrigger}(\{\textsc{RollbackCount}_i\}_{i=1}^{N_c})$}
\State $k_{\text{sus}} \gets \textsc{SuspiciousRound}()$
\State $\mathcal{C}_{active} \gets \Call{HybridVerification}{k_{\text{sus}}-1,\, \bot,\, \mathcal{C}_{active}}$
\EndIf
\EndWhile
\Function{FindFirstClean}{$C,\, k_{\text{start}},\, t_{\text{clean}},\, R_{\max}$}
\State $k \gets k_{\text{start}}$; \quad $r \gets 0$; \quad $b_{\mathrm{found}} \gets (k=t_{\text{clean}})$
\While{$k > t_{\text{clean}} \ \wedge\ r < R_{\max} \ \wedge\ \neg b_{\mathrm{found}}$}
\State $x \gets \textsc{DownloadTarget}(C, k)$
\If{$\textsc{DetectCorruption}(C,x)$}
\State $k \gets k-1$; \quad $r \gets r+1$; \quad $b_{\mathrm{found}} \gets (k=t_{\text{clean}})$
\Else
\State $b_{\mathrm{found}} \gets \texttt{true}$
\EndIf
\EndWhile
\State \textbf{return} $(k, r, b_{\mathrm{found}})$
\EndFunction
\Function{HybridVerification}{$j,\, C_{\text{trig}},\, \mathcal{C}_{active}$}
\State $\{\delta_i\}_{i\in\mathcal{C}_{active}} \gets \textsc{VerifyPair}(j,\mathcal{C}_{active})$
\State $\delta \gets \textsc{MajorityVote}(\{\delta_i\})$
\State $b_{\mathrm{corr}} \gets (\delta=\texttt{increase})$
\If{$b_{\mathrm{corr}}=\texttt{true}$}
\State $C^{\star} \gets \textsc{ClientOfCheckpoint}(j+1,\texttt{checkpoint\_to\_round})$
\If{$\textsc{AllowExpulsion}(C^{\star})$}
\State $\mathcal{C}_{active} \gets \mathcal{C}_{active}\setminus\{C^{\star}\}$
\EndIf
\State \textsc{RestoreAndRepair}$(j,j+1,\textsc{ConfiguredScope})$
\Else
\If{$C_{\text{trig}}\neq \bot$}
\State \textsc{RecordFailedTrigger}$(C_{\text{trig}})$
\Else
\State \textbf{skip}
\EndIf
\EndIf
\State \textbf{return} $\mathcal{C}_{active}$
\EndFunction
\Function{VerifyPair}{$j,\, \mathcal{C}_{active}$}
\For{$i \in \mathcal{C}_{active}$}
\State $m_{i,j} \gets \textsc{CountCorrupted}(i, j)$
\State $m_{i,j+1} \gets \textsc{CountCorrupted}(i, j+1)$
\State $\delta_i \gets \texttt{increase}$ if $m_{i,j+1} > m_{i,j}$ else $\texttt{no-increase}$
\EndFor
\State \textbf{return} $\{\delta_i\}_{i\in\mathcal{C}_{active}}$
\EndFunction
\end{algorithmic}
\end{minipage}%
}
\end{algorithm*}
\clearpage

For the passive mechanism, the verification is assumed to be unavailable.
For the active mechanism, there are no rollback requests by the clients. 
Therefore, we do not consider the server-triggered verification in the passive mechanism and active mechanism.

The hybrid mechanism is partial along the time dimension because rollback localization restricts triggered verification to the adjacent checkpoint pair $(TR_j,TR_{j+1})$ rather than scanning the entire rollback history. The optional submodel-sampled mode further makes the same pair-verification step partial along the submodel dimension. Let $B_s<N_s$ denote the submodel verification budget and let $R_s$ denote the number of independent sampled trials. For each localized pair $(TR_j,TR_{j+1})$, public randomness independent of the triggering client and of all target-submodel indices selects
\begin{align}
\Omega_r=\mathrm{Sample}([N_s],B_s;\mathrm{Hash}(j,r,\mathrm{session\ nonce})),
\end{align}
where $|\Omega_r|=B_s$. Each participating client verifies only the submodels in $\Omega_r$ at the two checkpoints and reports whether the number of corrupted sampled submodels increases from $TR_j$ to $TR_{j+1}$. If the majority reports an increase in any sampled trial, the sampled stage supplies a low-cost positive certificate; the mapped client is removed only if the allow-expulsion policy permits it, followed by state repair. If all sampled trials report no increase, the protocol does not immediately declare the transition clean and does not remove the triggering client. Instead, it conservatively falls back to the original full \textsc{VerifyPair} before any no-increase decision is used. This sample-then-fallback design prevents sparse selective corruption from escaping detection merely because the corrupted submodel was not sampled, while still allowing dense corruption to be confirmed with substantially lower cost.

Suppose that $m$ submodels become newly corrupted in the transition from $TR_j$ to $TR_{j+1}$. A single sampled trial detects the increase with probability
\begin{align}
\label{eq:phit}
p_{\mathrm{hit}}(B_s,m)
=1-\frac{\binom{N_s-m}{B_s}}{\binom{N_s}{B_s}},
\end{align}
with the convention that $\binom{N_s-m}{B_s}=0$ when $B_s>N_s-m$. With $R_s$ independent sampled trials, the sampled-stage detection probability becomes
\begin{align}
\label{eq:pdet}
P_{\mathrm{det}}(R_s,B_s,m)
=1-\left(1-p_{\mathrm{hit}}(B_s,m)\right)^{R_s}.
\end{align}
Consequently, the sampled stage reduces the per-participant pair-verification download and client-visible leakage from
\begin{align}
\label{eq:full_pair_cost}
C_{\mathrm{full}}=L_{\mathrm{full}}=2N_s|S|
\end{align}
to
\begin{align}
\label{eq:sample_pair_cost}
C_{\mathrm{sample}}=L_{\mathrm{sample}}=2R_sB_s|S|
\end{align}
when the protocol spends the full sampled budget. If the verifier stops as soon as a sampled trial detects an increase and otherwise falls back to the full verifier, the expected per-participant pair-verification cost is
\begin{align}
\label{eq:expected_sample_cost}
\mathbb{E}[C_{\mathrm{pair}}]
=2|S|\left[B_s\frac{1-(1-p_{\mathrm{hit}})^{R_s}}{p_{\mathrm{hit}}}+N_s(1-p_{\mathrm{hit}})^{R_s}\right]
\end{align}
for $p_{\mathrm{hit}}>0$, and the first term is interpreted as $B_sR_s$ when $p_{\mathrm{hit}}=0$. Equation~\eqref{eq:expected_sample_cost} shows that dense corruption can be localized with small sampled cost, whereas sparse corruption automatically invokes the full fallback and therefore preserves the conservative integrity behavior of the original full verifier. To avoid probabilistically certifying a corrupted storage anchor, sampled verification is used only as a positive test for triggered hybrid pair verification; periodic verification for clean-anchor maintenance remains full, or equivalently must execute the full fallback before declaring an anchor clean.

\begin{remk}
\label{remk6}
The hybrid removal rule applies when the verifier distinguishes the corrupted transition from benign training behavior. The system-level simulations instantiate this condition through detectable synthetic corruption, and the task-level experiments instantiate it through the fixed sign-flip and model-replacement attacks.
Under the conservative full-verifier branch, each participating client must evaluate both checkpoints $TR_j$ and $TR_{j+1}$ and compare the numbers of corrupted submodels.
Hence, unlike active verification, which may stop once a corrupted submodel is detected in a time round, hybrid pair verification may require scanning all $N_s$ submodels in both checkpoints.
This can increase the per-event verification cost.
However, hybrid verification is invoked only after rollback localization has reduced the candidate window to one adjacent pair, and no further verification is needed once adversarial clients have been removed.
The optional sampled branch above reduces this per-event verification time, communication, and client-visible exposure in dense-corruption regimes while retaining the original full-verifier fallback in worst-case sparse regimes.

\end{remk}

\begin{remk}
\label{remk7}
The server-triggered branch generates candidates; \textsc{HybridVerification} controls client removal.
Rollback-pattern statistics are informative under a disciplined policy in which an honest client requests rollback after detecting corruption of its target submodel and stops at the first clean checkpoint.
If benign clients are allowed to issue unnecessary rollbacks, or if an adversary can tune its rollback frequency to resemble benign behavior, rollback counts alone may yield excessive false positives or delayed removals.
Accordingly, a server-triggered alarm initiates \textsc{HybridVerification}; a no-increase outcome preserves the client set, and an uncorroborated client trigger updates the failed-trigger counter.
In deployments with weak rollback-pattern separation, the server-triggered branch should either be disabled or combined with additional signals such as the norm/lift/accuracy score in~\eqref{eq:detector_score}.
\end{remk}

\section{Numerical Results}
\label{sec:numerical}

We report two complementary experimental layers. Sections~\ref{subsec:task_cifar} and~\ref{subsec:realdata_cifar} present serialized CIFAR-10 experiments measuring downstream accuracy/loss, ASR/lift, attacker removal, detector behavior, and sampled-verifier integrity. Sections~\ref{subsec:sim_setup}-\ref{subsec:leakage} use the C-based simulator to measure large-scale completion time, communication load, client-visible leakage, detector-error sensitivity, and sampled-verifier cost. The simulator uses the $\lambda$-driven corruption model in Section~\ref{sec:system_model}; the CIFAR-10 experiments instantiate norm-matched sign-flip poisoning and a model-replacement backdoor.

The task-level configurations are finite-update stress tests of the serialized control plane: the sign-flip benchmark uses 80 or 100 retained updates, and the backdoor benchmark uses 240. The resulting clean accuracies reflect these limited training budgets, so utility comparisons are made within matched configurations rather than against convergence-tuned CIFAR-10 training. The sign-flip benchmark instantiates a scheduled single-honest validator, whereas the backdoor detector is an attack-specific oracle-informed offline evaluator. All task-level results below use these evaluator placements.

\subsection{Task-level CIFAR-10 benchmark under the serialized control plane}
\label{subsec:task_cifar}

We evaluate the none/passive/active/hybrid control-plane mechanisms on a CIFAR-10 sign-flip benchmark with ten one-vs-rest binary convolutional submodels. Each submodel has six convolution layers at CIFAR base width 64, uses binary cross-entropy with logits, and retains PyTorch default initialization. Local optimization uses Adam with learning rate $10^{-3}$, weight decay $10^{-4}$, batch size 128, and three epochs per scheduled turn.

We use $N_c=20$ round-robin client slots, fixed target-submodel assignments, and five retained uploads per active honest client. Each client partition contains 800 target-positive and 900 negative training examples and 180 target-positive and 270 negative validation examples. Each shared-reference minibatch contains 127 examples per submodel: 64 target-positive examples and 7 examples from each of the other 9 classes. The clean rows use 20 active honest clients and 100 retained updates. Attacked rows use 16 honest writers and 4 attackers with an 80-honest-update target. The matched-clean control preserves the same 20 slots, seed-specific partition, target roster, and designated attacker identities, while replacing the four attackers with state-neutral silent slots and retaining the 80-update target. Silent turns perform no training, upload, checkpoint mutation, or validation.

For attacked rows, each attacker first computes the honest target-submodel update and then applies a norm-matched target-submodel sign flip with scale 5.0 immediately before aggregation. Per-turn loader and training seeds derive deterministically from the campaign seed, round, client, submodel, and stream. The GPU runtime uses fast-math operations without bitwise-deterministic enforcement, and the table reports one run for each of 10 seeds.

Section~\ref{sec:methodology} specifies an every-client verifier with majority voting, while Table~\ref{tab:signflip_cifar} uses the scheduled single-honest-validator instantiation stated above. Its adjacent \textsc{VerifyPair} declares strict worsening when loss exceeds $1.20$ times the anchor loss or accuracy falls more than $0.10$ below anchor accuracy. The task-level evaluator also reads plaintext same-target metadata and corroborates non-improvement when accuracy gain is below $0.01$ or loss is at least $0.995$ times its anchor. In each of the active and hybrid arms, 33 of 40 attacker expulsions are corroborated by strict pair worsening, while 7 are decided only by this non-improvement shortcut. Consequently, these task-level rows are outcomes of the privacy-relaxed evaluator rather than direct executions of Algorithm~\ref{alg:hybrid}'s identity-oblivious $\delta=\textsc{increase}$ rule. Confirmed recovery applies the full- or target-scoped state, history, mapping, accounting, and verification-randomness repair described in Section~\ref{sec:methodology}. In the hybrid rows, the anomaly threshold is 1.5 and detector-driven expulsion is disabled; the server-anomaly detector produces zero triggers across all 80 runs. The measured hybrid behavior therefore comes from rollback localization and local pair verification.

This benchmark evaluates downstream learning and attack mitigation under norm-matched model poisoning. The evaluator stacks the ten one-vs-rest logits and predicts the class by argmax. Clean top-1 accuracy is the common utility metric across the task-level experiments; clean loss is binary cross-entropy for this submodel bank and multiclass cross-entropy for the ResNet backdoor benchmark. Table~\ref{tab:signflip_cifar} reports seeds 1--10, and Table~\ref{tab:task_signflip_sampled_fallback} reports the sampled-verifier evaluation over seeds 1--3.

\begin{table*}[t]
\centering
\caption{CIFAR-10 sign-flip model-poisoning stress test under the serialized IT-PFSL control plane. Values are mean $\pm$ sample standard deviation over seeds 1--10. The matched-clean row uses the same 20 slots, with 16 active honest writers, 4 silent slots, and no malicious write. ``Clean acc.'' is final top-1 accuracy obtained by taking the argmax over the ten one-vs-rest submodel logits; ``Clean loss'' is the corresponding binary cross-entropy.}
\label{tab:signflip_cifar}
\resizebox{\textwidth}{!}{%
\begin{tabular}{lcccccccc}
\toprule
Attack & Defense & Clean acc. & Clean loss & Valid/target updates & Dropped attacker uploads & Removed attackers & Removed honest & Attacked submodels \\
\midrule
Clean & None & $0.6175\pm0.0240$ & $3.5720\pm0.5627$ & $100.0\pm0.0/100.0\pm0.0$ & $0.0\pm0.0$ & $0.0\pm0.0$ & $0.0\pm0.0$ & N/A \\
Clean & Passive & $0.6160\pm0.0208$ & $3.6419\pm0.5885$ & $100.0\pm0.0/100.0\pm0.0$ & $0.0\pm0.0$ & $0.0\pm0.0$ & $0.0\pm0.0$ & N/A \\
Clean & Active & $0.6077\pm0.0138$ & $3.8641\pm0.7588$ & $100.0\pm0.0/100.0\pm0.0$ & $0.0\pm0.0$ & $0.0\pm0.0$ & $0.0\pm0.0$ & N/A \\
Clean & Hybrid & $0.6101\pm0.0185$ & $3.8409\pm0.6163$ & $100.0\pm0.0/100.0\pm0.0$ & $0.0\pm0.0$ & $0.0\pm0.0$ & $0.0\pm0.0$ & N/A \\
Matched clean (16H/80) & None & $0.5861\pm0.0240$ & $3.9720\pm0.4323$ & $80.0\pm0.0/80.0\pm0.0$ & $0.0\pm0.0$ & $0.0\pm0.0$ & $0.0\pm0.0$ & N/A \\
Sign-flip & None & $0.1000\pm0.0000$ & N/A & $80.0\pm0.0/80.0\pm0.0$ & $0.0\pm0.0$ & $0.0\pm0.0$ & $0.0\pm0.0$ & $4.0\pm0.0$ \\
Sign-flip & Passive & $0.1000\pm0.0000$ & N/A & $80.0\pm0.0/80.0\pm0.0$ & $13.9\pm1.4$ & $0.0\pm0.0$ & $0.0\pm0.0$ & $4.0\pm0.0$ \\
Sign-flip & Active & $0.5696\pm0.0288$ & $3.7764\pm0.6110$ & $80.0\pm0.0/80.0\pm0.0$ & $4.0\pm0.0$ & $4.0\pm0.0$ & $0.0\pm0.0$ & $4.0\pm0.0$ \\
Sign-flip & Hybrid & $0.5803\pm0.0425$ & $3.7552\pm0.7341$ & $80.0\pm0.0/80.0\pm0.0$ & $4.0\pm0.0$ & $4.0\pm0.0$ & $0.0\pm0.0$ & $4.0\pm0.0$ \\
\bottomrule
\end{tabular}%
}
\end{table*}

Table~\ref{tab:signflip_cifar} separates the 20-honest/100-update clean rows from the matched 16-honest/80-update control. The matched control, sign-flip none, active, and hybrid arms reach clean accuracy $0.5861\pm0.0240$, $0.1000\pm0.0000$, $0.5696\pm0.0288$, and $0.5803\pm0.0425$, respectively. With matched clean minus the attacked arm as the paired direction, the same-seed differences are $+0.4861\pm0.0240$ for none, $+0.0165\pm0.0320$ for active, and $+0.0058\pm0.0411$ for hybrid. The active and hybrid mean differences are smaller than their across-seed sample standard deviations of $0.0320$ and $0.0411$. Both mechanisms remove all four attackers and no honest clients in each of the 10 seeds. Passive rollback drops several attacker uploads, but the finite retained-update schedule can end with an unverified poisoned state. The backdoor benchmark below evaluates the mechanisms under semantic model replacement.

\subsection{CIFAR-10 model-replacement backdoor and detector validation}
\label{subsec:realdata_cifar}

We next evaluate the mechanisms on CIFAR-10 using a Bagdasaryan-style model-replacement backdoor benchmark~\cite{ref-BagdasaryanBackdoor}. The experiment trains one width-reduced CIFAR ResNet-18 with a $3\times3$ stride-1 stem, channel widths 32/64/128/256, 2/2/2/2 residual blocks, average pooling, and a $256\to10$ linear layer. The model has 2,797,610 float32 parameters (approximately 10.672 MiB). Protocol accounting uses $N_s=3$ logical submodels, $N_{\mathrm{serv}}=5$, and $\alpha=1.2$ to normalize communication around this single trained model. The utility-control and storage-constrained tables report seeds 1--10 and target 240 valid honest updates unless stated otherwise.
This benchmark complements the sign-flip stress test by measuring semantic backdoor behavior through clean accuracy, attack success rate (ASR), lift, and score-threshold detector outcomes under the serialized accounting abstraction.

The semantic ``wall'' backdoor uses fixed CIFAR image indices with Gaussian noise 0.01 and target label 2. The storage-constrained stress runs use model-replacement scale 20, poison learning rate 0.02, two poisoned samples per batch, and a poison start at epoch 186 that is reapplied on scheduled adversary turns. In the utility table, the no-defense and benign-scaled conditions use scale 20 and learning rate 0.02 at epochs 230, 232, 234, 236, 238, and 240; the two hybrid conditions use scale 15 and learning rate 0.015 at epochs 230 and 232. ASR is the fraction of 1000 fixed trigger images predicted as target label 2. The clean target rate uses clean samples whose true label differs from 2, and lift equals ASR minus that clean target rate.

The task implementation emulates protocol traffic through normalized submodel-size accounting: a normal round costs $\alpha+N_{\mathrm{serv}}N_s$, a rollback costs $\alpha$, active verification costs $6N_s$ per client-triggered detection, hybrid pair verification costs $2N_s$, and server-triggered detection adds model-parameter transfer when it coincides with a charged client-triggered branch.

\begin{table*}[t]
\centering
\caption{CIFAR-10 utility-control results under retained-valid-update matching. Values are mean $\pm$ standard deviation over seeds 1-10.}
\label{tab:cifar_utility}
\resizebox{\textwidth}{!}{%
\begin{tabular}{lcccccc}
\toprule
Condition & Clean acc. & Final ASR & Final lift & Retained valid updates & Rejected updates & Server hits \\
\midrule
Clean serialized baseline & $0.5396\pm0.0166$ & N/A & N/A & $240.0\pm0.0$ & $0.0\pm0.0$ & $0.0\pm0.0$ \\
No-defense attack & $0.5910\pm0.0129$ & $0.3354\pm0.0626$ & $0.2875\pm0.0653$ & $240.0\pm0.0$ & $0.0\pm0.0$ & $0.0\pm0.0$ \\
Benign scaled-update control & $0.6591\pm0.0266$ & $0.0000\pm0.0000$ & $-0.0791\pm0.0396$ & $240.0\pm0.0$ & $0.0\pm0.0$ & $0.0\pm0.0$ \\
Hybrid detector, $\tau=1$ & $0.5269\pm0.0207$ & $0.0000\pm0.0000$ & $-0.0773\pm0.0539$ & $240.0\pm0.0$ & $1.2\pm0.4$ & $1.2\pm0.4$ \\
Hybrid detector, $\tau=2$ & $0.5321\pm0.0166$ & $0.0000\pm0.0000$ & $-0.0606\pm0.0390$ & $240.0\pm0.0$ & $1.0\pm0.0$ & $1.0\pm0.0$ \\
\bottomrule
\end{tabular}%
}
\end{table*}

Table~\ref{tab:cifar_utility} compares downstream model performance while holding the number of retained valid updates fixed. The clean serialized baseline reaches $0.5396\pm0.0166$ clean accuracy. The no-defense attack reaches $0.5910\pm0.0129$ while retaining malicious updates and leaving final ASR $0.3354\pm0.0626$. Removing poison samples while retaining model-replacement scaling raises clean accuracy to $0.6591\pm0.0266$ and keeps ASR at zero, showing that the finite training schedule is sensitive to the effective update magnitude. Both hybrid detector thresholds suppress final ASR to zero while preserving the $240/240$ retained-valid-update target; $\tau=2$ reaches slightly higher clean accuracy than $\tau=1$ with $1.0\pm0.0$ rejected updates and server hits.

\begin{table*}[t]
\centering
\caption{CIFAR-10 storage-constrained stress experiment. Values are mean $\pm$ standard deviation over seeds 1-10. Communication and leakage are normalized in submodel-size units.}
\label{tab:cifar_stress}
\resizebox{\textwidth}{!}{%
\begin{tabular}{lcccccccccc}
\toprule
Mechanism & Clean acc. & Final ASR & Final lift & Valid updates & Completion rounds & Norm. time & Comm. & Recovery comm. & Leakage & Failure \\
\midrule
Passive, storage constrained & $0.5272\pm0.0214$ & $0.7140\pm0.1488$ & $0.6467\pm0.1198$ & $185/240$ & $186.0\pm0.0$ & $168.52\pm0.00$ & $3013.2\pm0.0$ & $0.0\pm0.0$ & $0.0\pm0.0$ & clean anchor missing \\
Active & $0.5303\pm0.0171$ & $0.0013\pm0.0041$ & $-0.0557\pm0.0486$ & $240/240$ & $248.0\pm0.0$ & $227.86\pm0.00$ & $4171.2\pm0.0$ & $153.6\pm0.0$ & $152.0\pm0.0$ & no \\
Hybrid, anomaly off & $0.5271\pm0.0296$ & $0.0001\pm0.0003$ & $-0.0594\pm0.0595$ & $240/240$ & $248.0\pm0.0$ & $225.78\pm0.00$ & $4075.2\pm0.0$ & $57.6\pm0.0$ & $56.0\pm0.0$ & no \\
Hybrid, anomaly on ($\tau=2$) & $0.5285\pm0.0198$ & $0.0036\pm0.0114$ & $-0.0833\pm0.0736$ & $240/240$ & $248.8\pm1.0$ & $225.56\pm1.01$ & $4045.3\pm21.6$ & $14.8\pm7.0$ & $13.0\pm6.9$ & no \\
\bottomrule
\end{tabular}%
}
\end{table*}

Table~\ref{tab:cifar_stress} reports the storage-constrained stress setting. Passive stops after 185 retained valid updates because the required clean anchor falls outside the storage window, leaving final ASR $0.7140\pm0.1488$. Active and both hybrid variants reach all 240 retained valid updates, retain no malicious updates, and keep final ASR near zero. Active verification incurs $153.6$ units of recovery communication and $152.0$ units of client-visible leakage. Hybrid localization reduces these values to $57.6$ and $56.0$, and anomaly-aware hybrid at $\tau=2$ further reduces them to $14.8\pm7.0$ and $13.0\pm6.9$ while maintaining comparable clean utility.

\begin{table*}[t]
\centering
\caption{Seed-separated detector-threshold analysis. Calibration uses seeds 1--5 ($n=318$), evaluation uses seeds 6--10 ($n=313$), and $\tau$ is selected from the calibration split.}
\label{tab:detector_sensitivity}
\resizebox{\textwidth}{!}{%
\begin{tabular}{lcccccccccccc}
\toprule
Split & $\tau$ & TP & FP & FN & TN & Precision & Recall & FPR & FNR & Accuracy & Balanced acc. & F1 \\
\midrule
Calibration & 1 & 39 & 28 & 0 & 251 & $0.5821$ & $1.0000$ & $0.1004$ & $0.0000$ & $0.9119$ & $0.9498$ & $0.7358$ \\
Calibration & 2 (selected) & 39 & 4 & 0 & 275 & $0.9070$ & $1.0000$ & $0.0143$ & $0.0000$ & $0.9874$ & $0.9928$ & $0.9512$ \\
Calibration & 3 & 0 & 0 & 39 & 279 & N/A & $0.0000$ & $0.0000$ & $1.0000$ & $0.8774$ & $0.5000$ & N/A \\
Evaluation & 2 (selected) & 34 & 4 & 0 & 275 & $0.8947$ & $1.0000$ & $0.0143$ & $0.0000$ & $0.9872$ & $0.9928$ & $0.9444$ \\
\bottomrule
\end{tabular}%
}
\end{table*}

Table~\ref{tab:detector_sensitivity} evaluates detector-score discrimination with seed-separated calibration and evaluation. Calibration seeds 1--5 select $\tau=2$. On evaluation seeds 6--10, this threshold gives TP/FP/FN/TN $=34/4/0/275$, precision $0.8947$, recall $1.0000$, FPR $0.0143$, FNR $0.0000$, accuracy $0.9872$, balanced accuracy $0.9928$, and F1 $0.9444$. Tables~\ref{tab:cifar_utility} and~\ref{tab:cifar_stress} report the corresponding end-to-end training outcomes for their executed detector settings.

The sign-flip and backdoor benchmarks use different model architectures and loss functions, with clean top-1 accuracy providing the shared utility measure. In the backdoor benchmark, passive recovery stops before the retained-update target and leaves high final ASR, whereas active and hybrid reach the target and suppress the backdoor under the oracle-informed evaluator. The seed-separated analysis quantifies detector discrimination on held-out seeds.

\subsection{System-level simulation setup}
\label{subsec:sim_setup}

We consider a federated learning system with $N_c$ clients collaborating to train $N_s$ submodels, where each submodel has size $|S|=1000$ units. The system employs $N_{\mathrm{serv}}=5$ servers for distributed storage and computation. The communication parameters are set to $C_d=200$ units/time and $C_u=50$ units/time, with PIR overhead factor $\alpha=1.2$. The computational delays are $T_{\mathrm{dec}}=0.1$ time units for decoding and $T_t=0.5$ time units for local training. The adversarial behavior is parameterized by a corruption-count distribution $\lambda$ with exponential decay rate 0.01, so that $\lambda_i$ is the probability that an adversarial client corrupts exactly $i$ submodels in one round.

\begin{figure*}[t]
\centering
\begin{subfigure}[b]{0.48\textwidth}
\centering
\includegraphics[width=\textwidth]{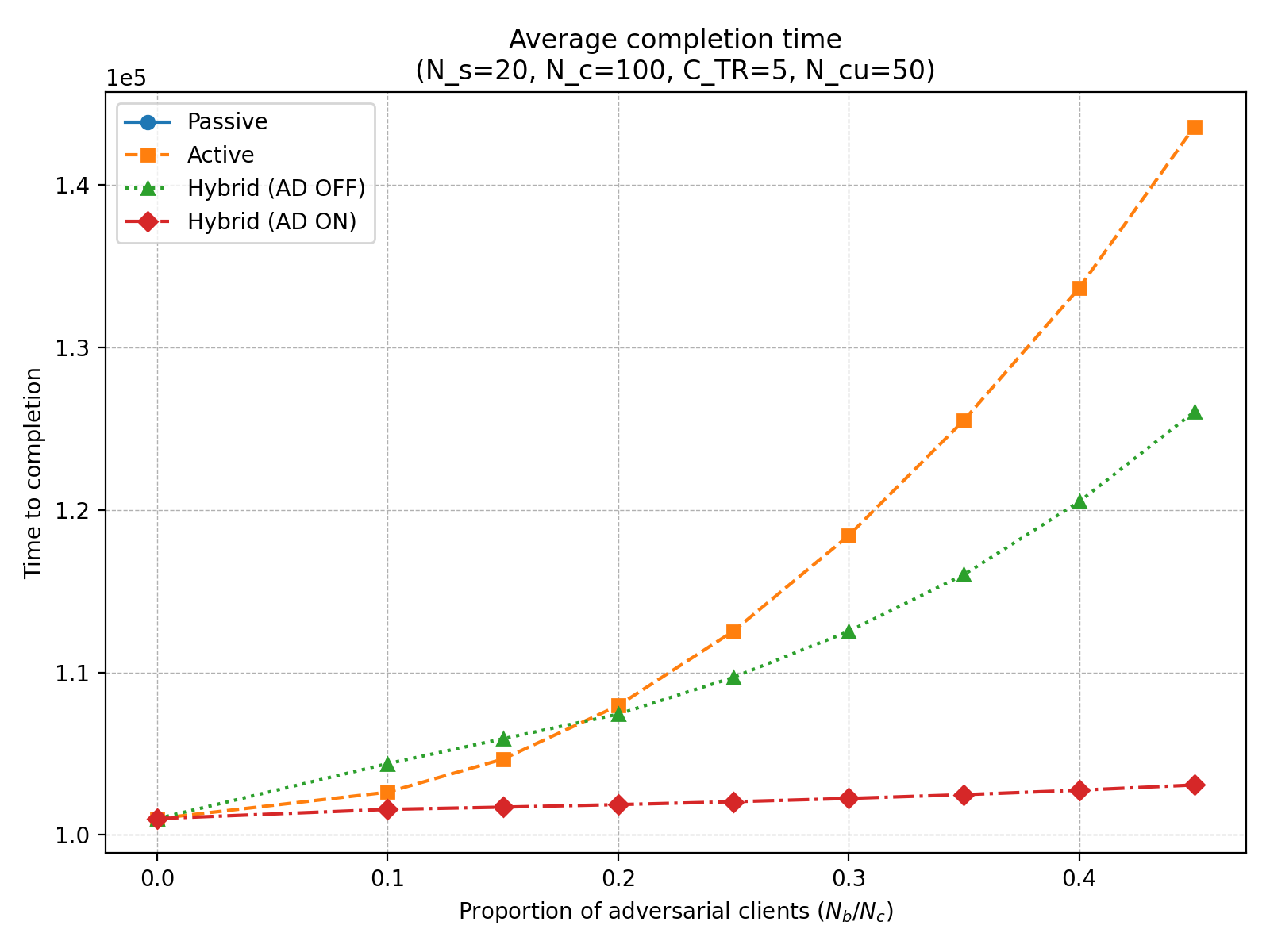}
\caption{$N_s=20$, $N_c=100$, $C_{TR}=5$, $N_{cu}=50$}
\label{graph1}
\end{subfigure}%
\hfill%
\begin{subfigure}[b]{0.48\textwidth}
\centering
\includegraphics[width=\textwidth]{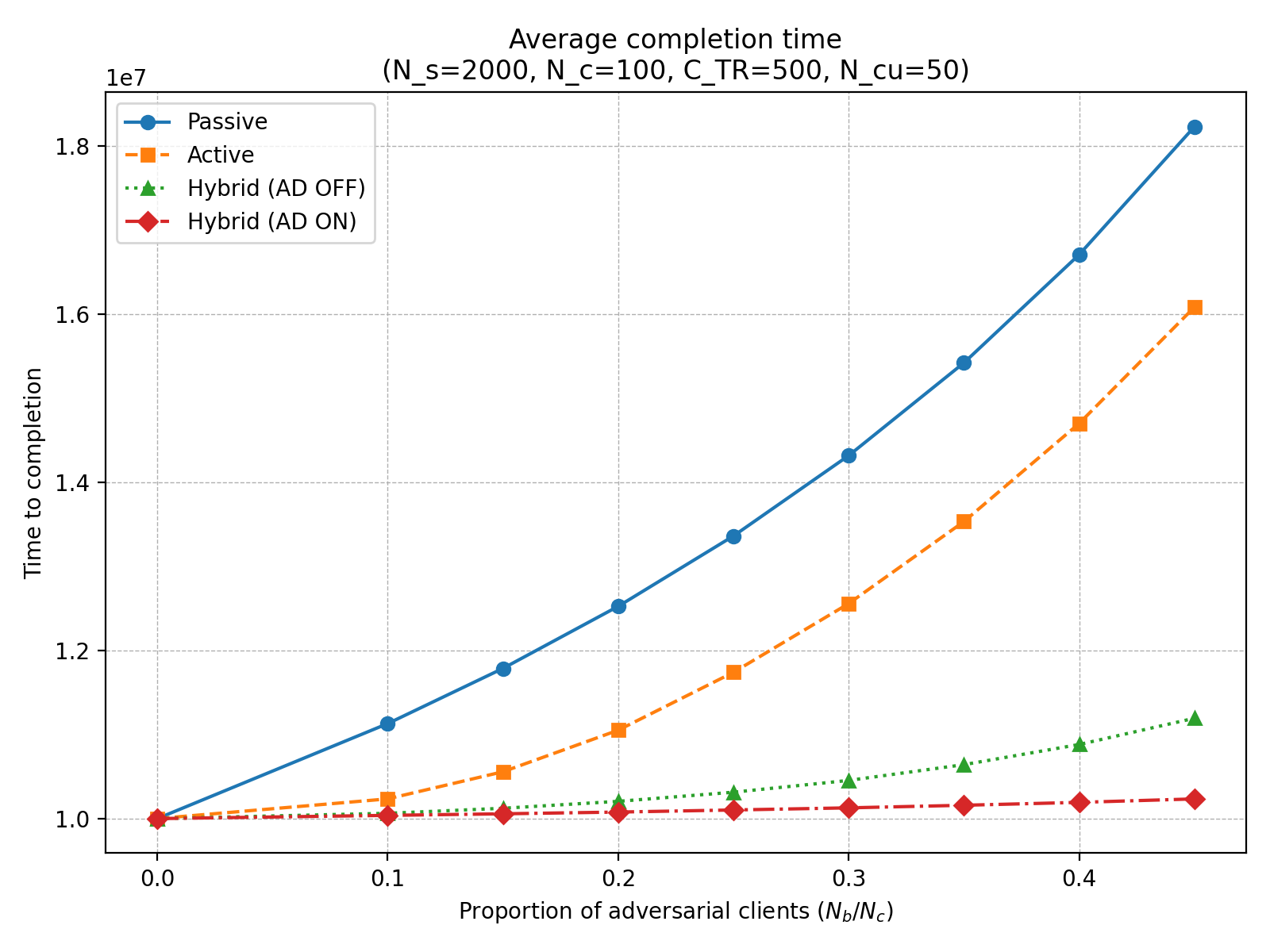}
\caption{$N_s=2000$, $N_c=100$, $C_{TR}=500$, $N_{cu}=50$}
\label{graph2}
\end{subfigure}
\vspace{0.5cm}
\begin{subfigure}[b]{0.48\textwidth}
\centering
\includegraphics[width=\textwidth]{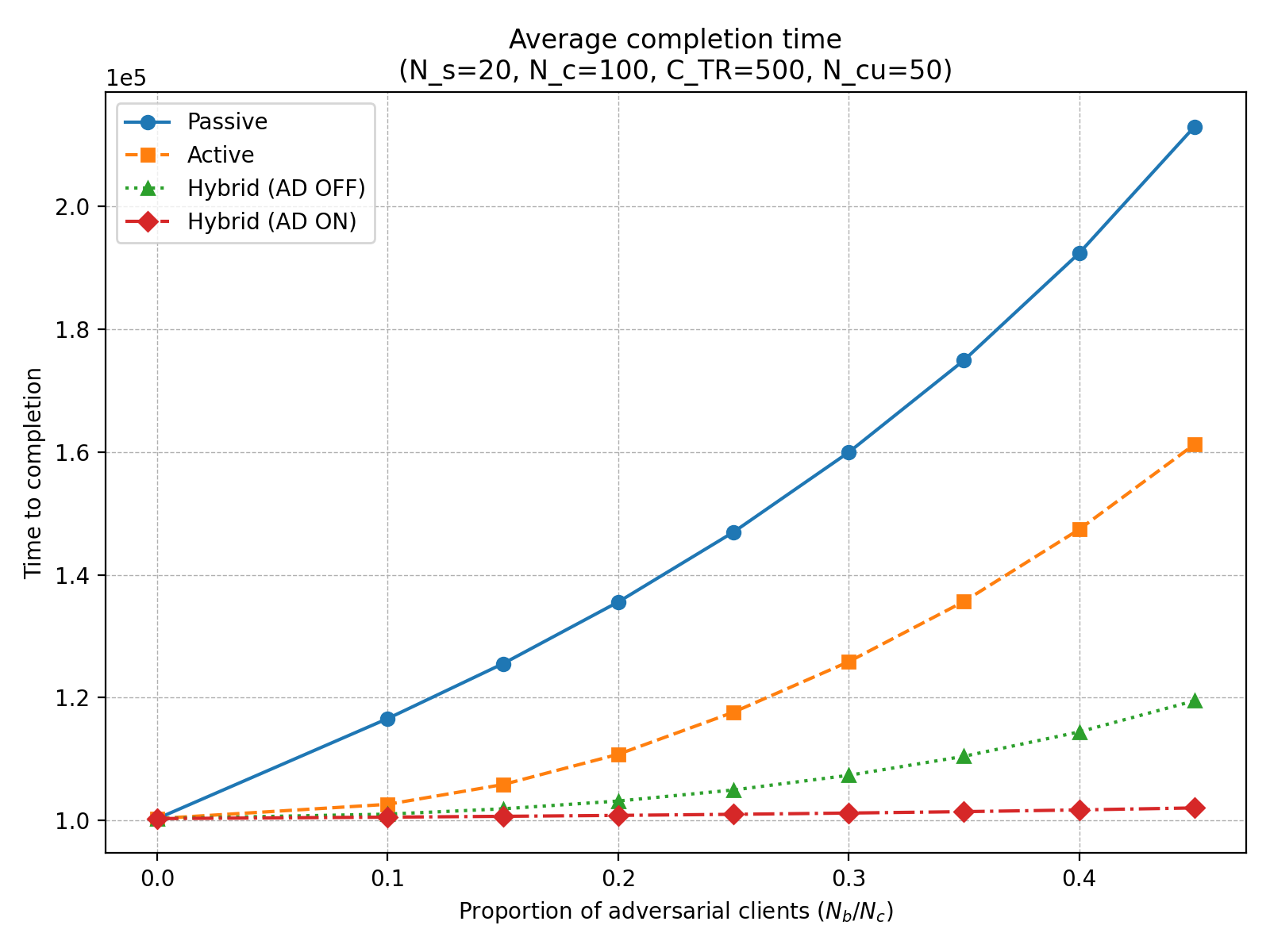}
\caption{$N_s=20$, $N_c=100$, $C_{TR}=500$, $N_{cu}=50$}
\label{graph3}
\end{subfigure}%
\hfill%
\begin{subfigure}[b]{0.48\textwidth}
\centering
\includegraphics[width=\textwidth]{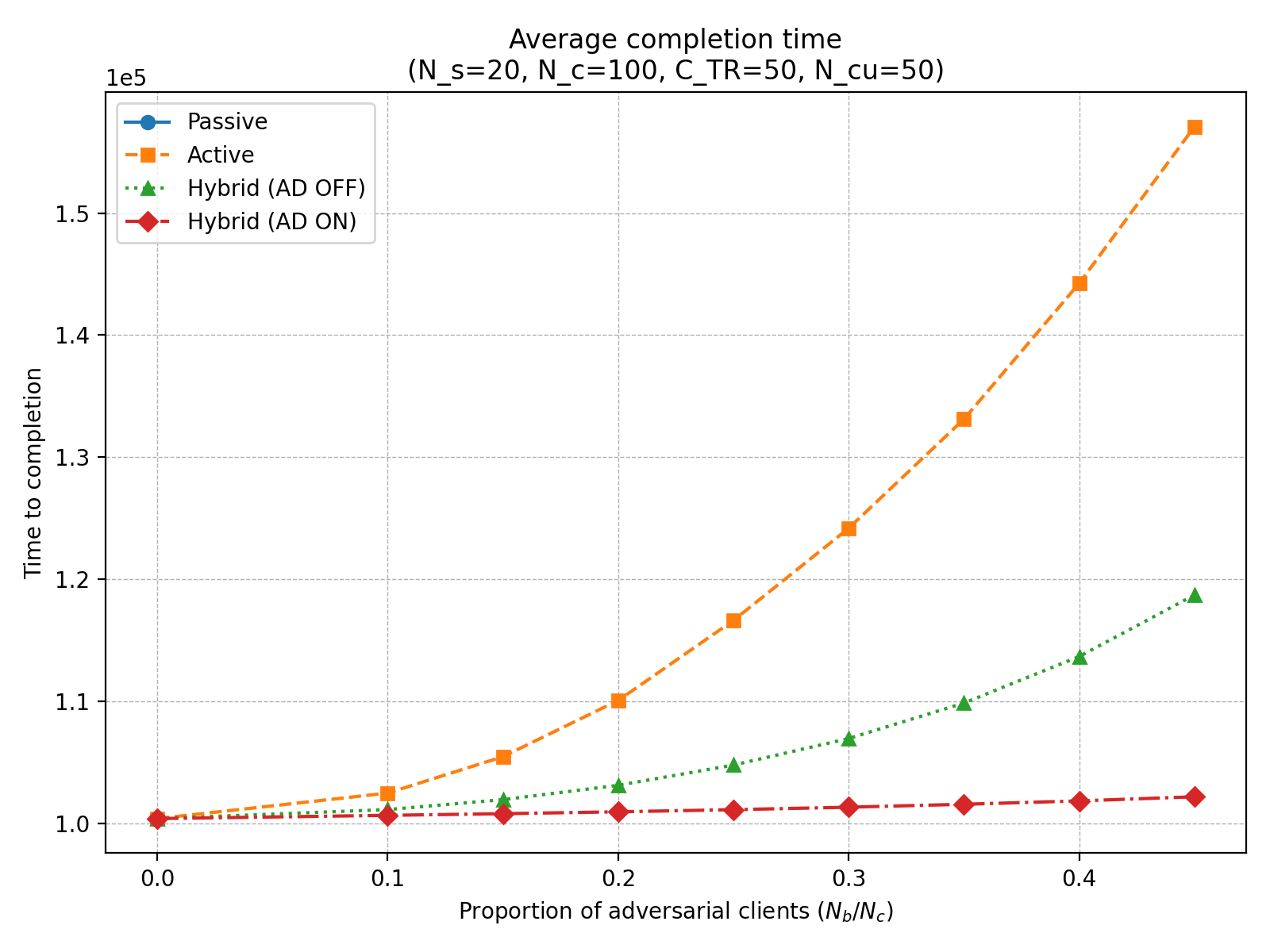}
\caption{$N_s=20$, $N_c=100$, $C_{TR}=50$, $N_{cu}=50$}
\label{graph4}
\end{subfigure}
\caption{Average completion time comparison under different parameter settings}
\label{simres}
\end{figure*}

The parameter ranges are chosen to stress the specific bottlenecks identified by the analysis. We vary $N_s\in\{20,200,2000\}$ to cover small, medium, and very large submodel collections; $N_c\in\{100,1000\}$ to span moderate and large client populations; $N_{cu}\in\{50,500\}$ to represent short and long learning horizons; $C_{TR}\in\{5,50,500,5000\}$ to move from highly storage-constrained checkpointing to relaxed storage; and $T_v\in\{0.05,0.25\}$ so that verification ranges from relatively cheap to a cost comparable to local training. The simulator supports the Cartesian product of these values. Figs.~\ref{simres}-\ref{simres3} report four representative scenario families: a storage-limited regime, a verification-heavy large-$N_s$ regime, a large-storage regime, and an intermediate regime.

For each configuration, we vary the number of adversarial clients from 0 to $0.45N_c$, respecting the standing assumption $N_h>N_a$. We compare the three mechanisms with respect to average completion time, average communication load, and average privacy leakage per client. The main curves in Figs.~\ref{simres}-\ref{simres3} are generated from the baseline simulator with the idealized client-side detector of Remark~\ref{remk1} and the ideal server-side anomaly detector discussed in Section~\ref{sec:methodology}. These curves use the conservative full-verifier setting $B_s=N_s$; the optional submodel-sampled pair verifier is evaluated separately as a localized pair-verifier sensitivity study under the same corruption-density and cost assumptions. The simulator additionally supports non-ideal server-triggered anomaly detection with configurable false-positive and false-negative rates; we use that extension in the sensitivity study below.

\subsection{Average Completion Time Comparison Under Varying Adversarial Presence}

\label{subsec:completion}

The simulation results are shown in Fig.~\ref{simres}. We evaluate the total time required for all honest clients to complete their designated updates, which serves as the primary metric for assessing the efficiency of each mechanism. The graphs of the passive mechanism are not shown in Fig.~\ref{graph1} and Fig.~\ref{graph4} because the passive mechanism times out for those parameter settings, especially for lower $C_{TR}$. The four plotted scenario families fix $N_{cu}=50$ and $T_v=0.05$.

The curves show three main patterns. In the absence of adversarial clients ($N_a=0$), all three mechanisms perform identically. This case provides the no-adversary reference completion time. A larger number of submodels $N_s$ significantly increases the completion time in all three mechanisms, as shown by comparing Fig.~\ref{graph2} and Fig.~\ref{graph3}, because the upload amount scales linearly with $N_s$.

As the adversarial fraction increases, the completion-time gaps between mechanisms widen. The passive mechanism exhibits severe degradation, with completion times increasing sharply with the number of adversarial clients. For instance, in Fig.~\ref{graph2}, when $N_a=45$, representing 45\% adversarial presence, the passive mechanism requires approximately $1.823\times$ the baseline completion time. This increase occurs because adversarial clients can repeatedly corrupt submodels, forcing honest clients to perform rollbacks without eliminating the source of corruption.

Across the four reported scenario families, the hybrid mechanism with ideal anomaly detection yields the lowest completion time among the evaluated mechanisms. This is because the hybrid mechanism leverages both client-triggered verification based on rollback localization and server-triggered verification based on statistical anomaly detection. For instance, in Fig.~\ref{graph2}, when $N_a=45$, the hybrid mechanism requires only $1.023\times$ the baseline completion time, much smaller than the active and passive ratios.

\subsection{Sensitivity to Non-Ideal Server-Triggered Anomaly Detection}
\label{subsec:sim_detector_sensitivity}

To examine the practical effect of imperfect anomaly detection at system scale, we extended the simulator with a server-side detector false-positive rate $p_{fp}$ and false-negative rate $p_{fn}$. A suspicious client triggers the same pair verification as Algorithm~\ref{alg:hybrid}; hence a false positive adds verification overhead but does not directly remove an honest client, while a false negative delays removal of a truly adversarial client.

\begin{table}[t]
\centering
\caption{Sensitivity of the hybrid mechanism to non-ideal server-triggered anomaly detection in the representative setting $(N_s,N_c,C_{TR},N_{cu},N_a)=(20,100,50,50,45)$.}
\label{tab:nonideal_detector}
\begin{tabular}{ccccc}
\toprule
$p_{fp}$ & $p_{fn}$ & Avg. completion time & Ratio & Verified rounds \\
\midrule
0.00 & 0.00 & 102180.6 & 1.000 & 83.2 \\
0.01 & 0.05 & 118883.2 & 1.163 & 414.0 \\
0.05 & 0.10 & 118996.6 & 1.165 & 517.3 \\
0.10 & 0.20 & 119227.6 & 1.167 & 666.2 \\
\bottomrule
\end{tabular}
\end{table}

Table~\ref{tab:nonideal_detector} reports a representative medium-scale setting with $N_a/N_c=0.45$. At $(p_{fp},p_{fn})=(0.10,0.20)$, hybrid completion time increases by 16.7\% relative to the ideal-detector baseline, while the mean number of verified rounds rises from 83.2 to 666.2.

\subsection{Sensitivity to Submodel-Sampled Pair Verification}
\label{subsec:sampled_pair_verification}

\begin{figure*}[t]
\centering
\begin{subfigure}[b]{0.48\textwidth}
\centering
\includegraphics[width=\textwidth]{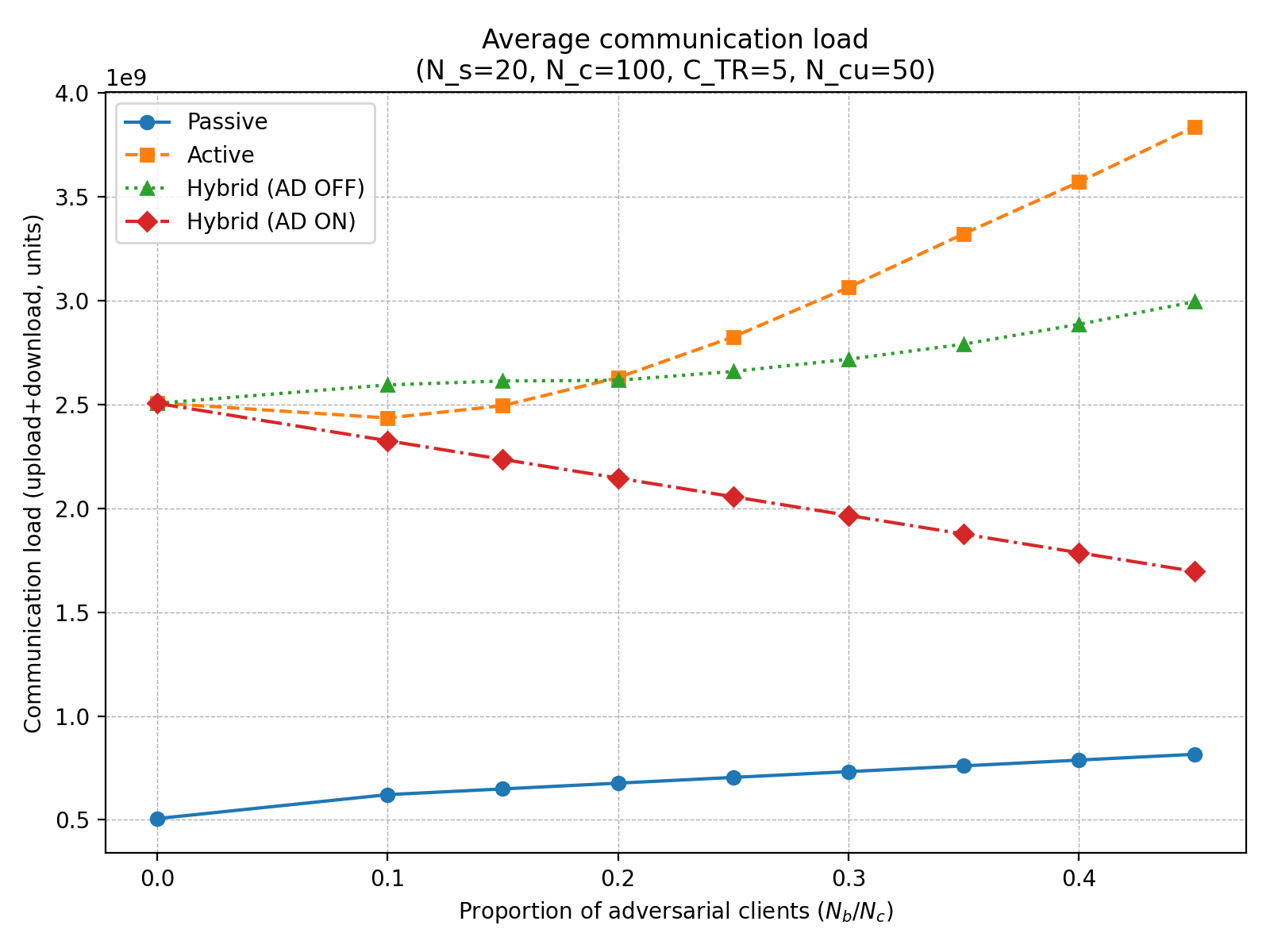}
\caption{$N_s=20$, $N_c=100$, $C_{TR}=5$, $N_{cu}=50$}

\label{comm1}

\end{subfigure}%
\hfill%
\begin{subfigure}[b]{0.48\textwidth}
\centering
\includegraphics[width=\textwidth]{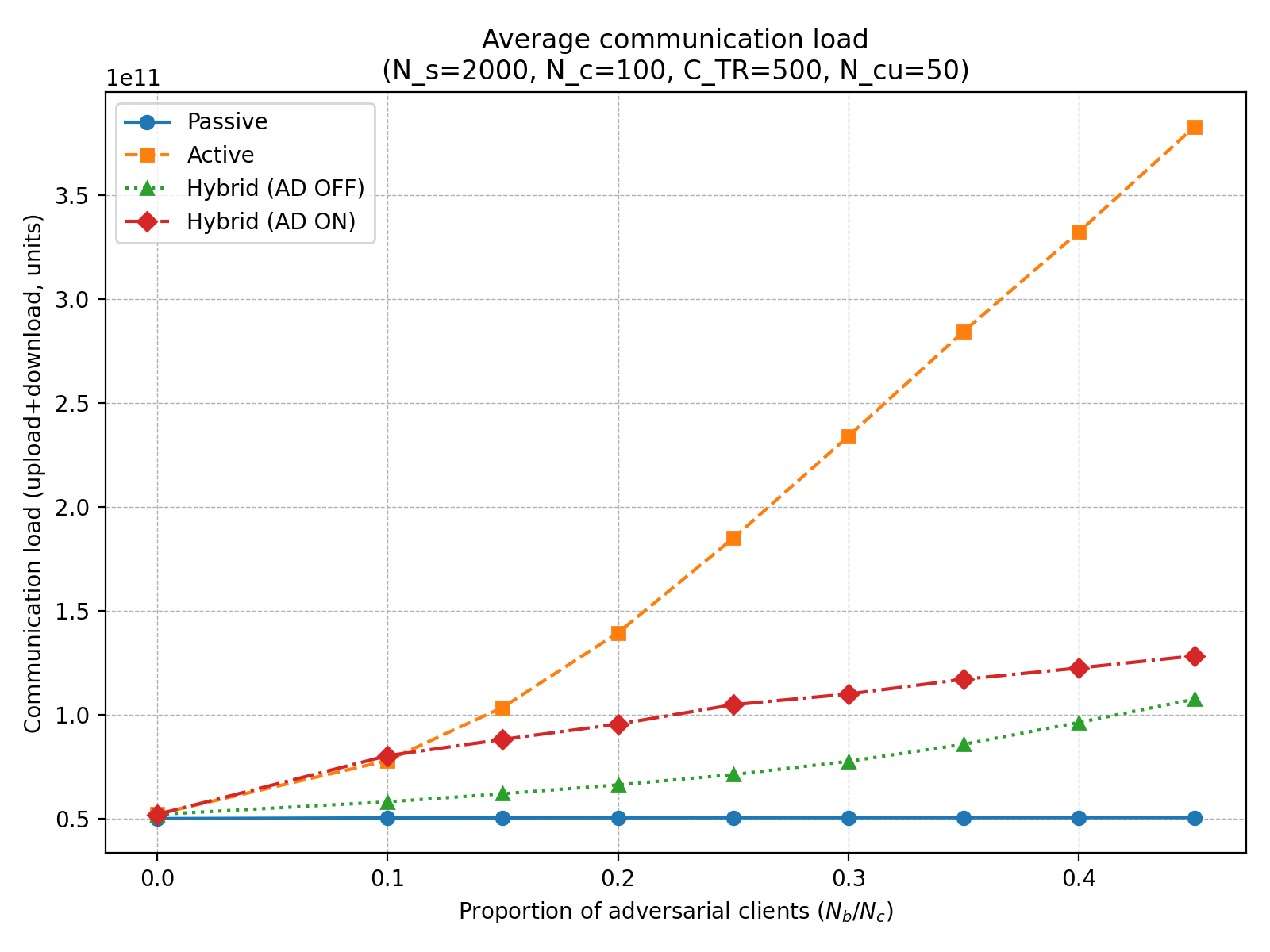}
\caption{$N_s=2000$, $N_c=100$, $C_{TR}=500$, $N_{cu}=50$}

\label{comm2}

\end{subfigure}
\vspace{0.5cm}
\begin{subfigure}[b]{0.48\textwidth}
\centering
\includegraphics[width=\textwidth]{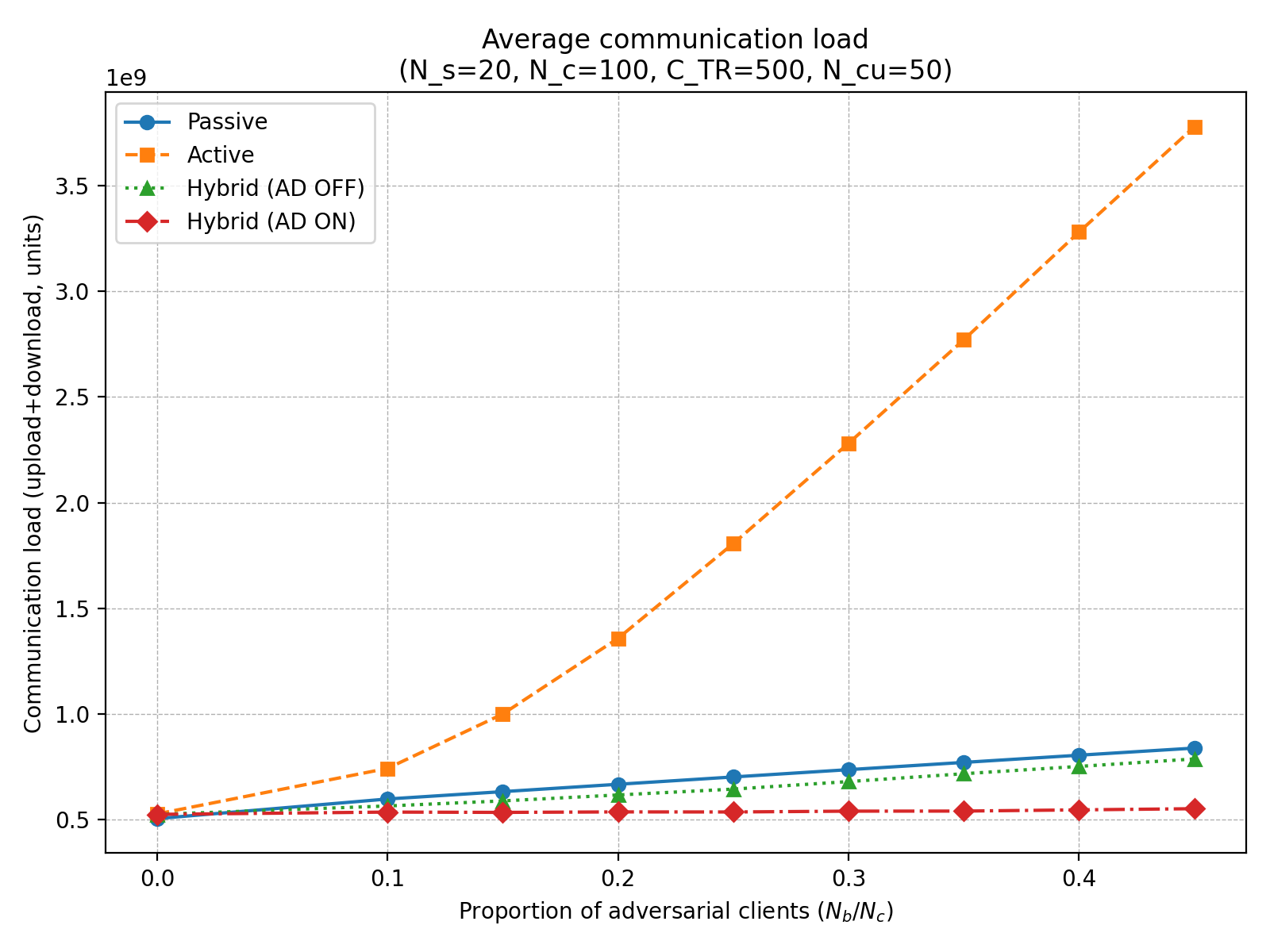}
\caption{$N_s=20$, $N_c=100$, $C_{TR}=500$, $N_{cu}=50$}

\label{comm3}

\end{subfigure}%
\hfill%
\begin{subfigure}[b]{0.48\textwidth}
\centering
\includegraphics[width=\textwidth]{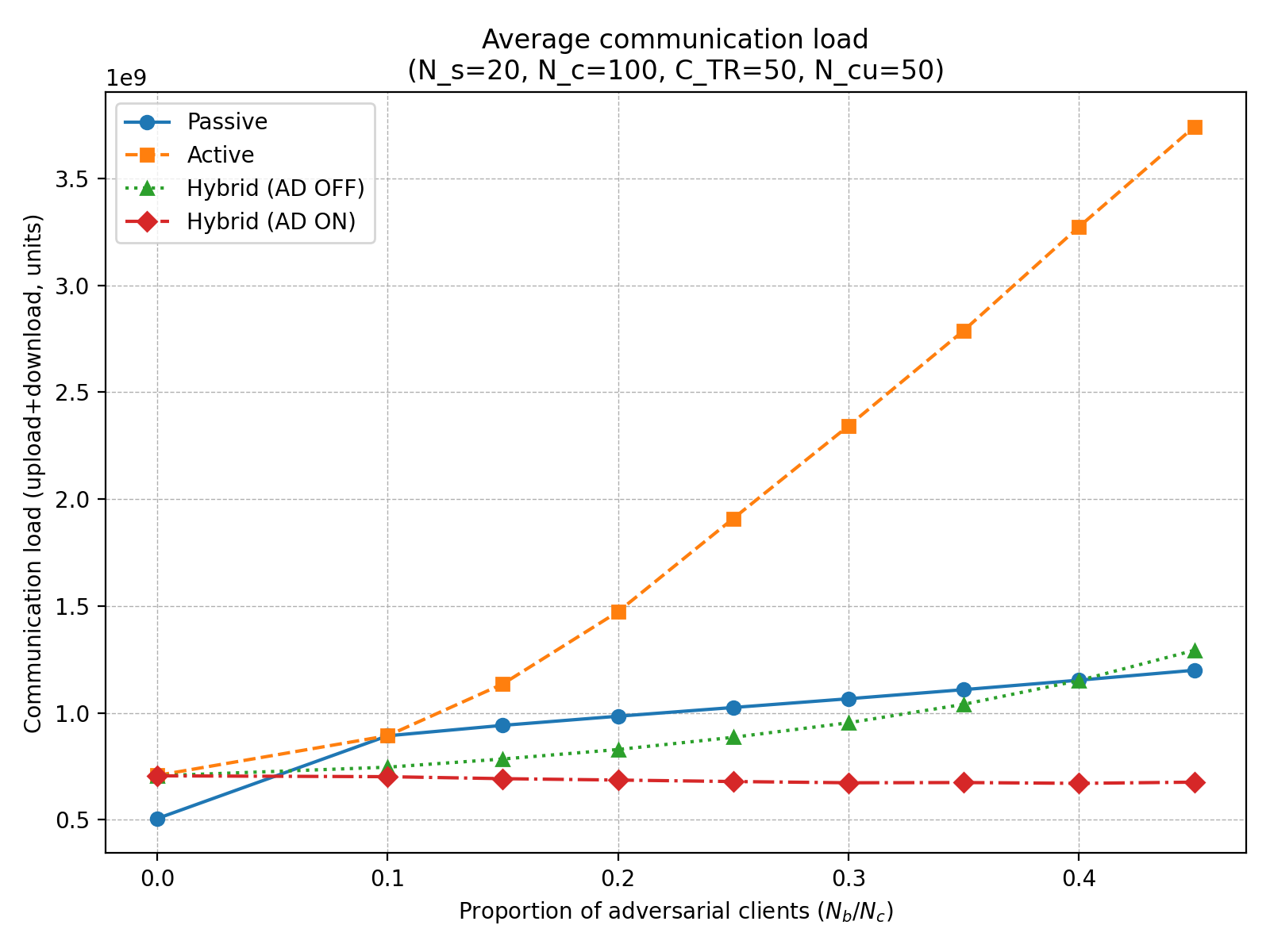}
\caption{$N_s=20$, $N_c=100$, $C_{TR}=50$, $N_{cu}=50$}

\label{comm4}

\end{subfigure}
\caption{Average communication load comparison under different parameter settings}
\label{simres2}
\end{figure*}

\begin{figure*}[t]
\centering
\begin{subfigure}[b]{0.48\textwidth}
\centering
\includegraphics[width=\textwidth]{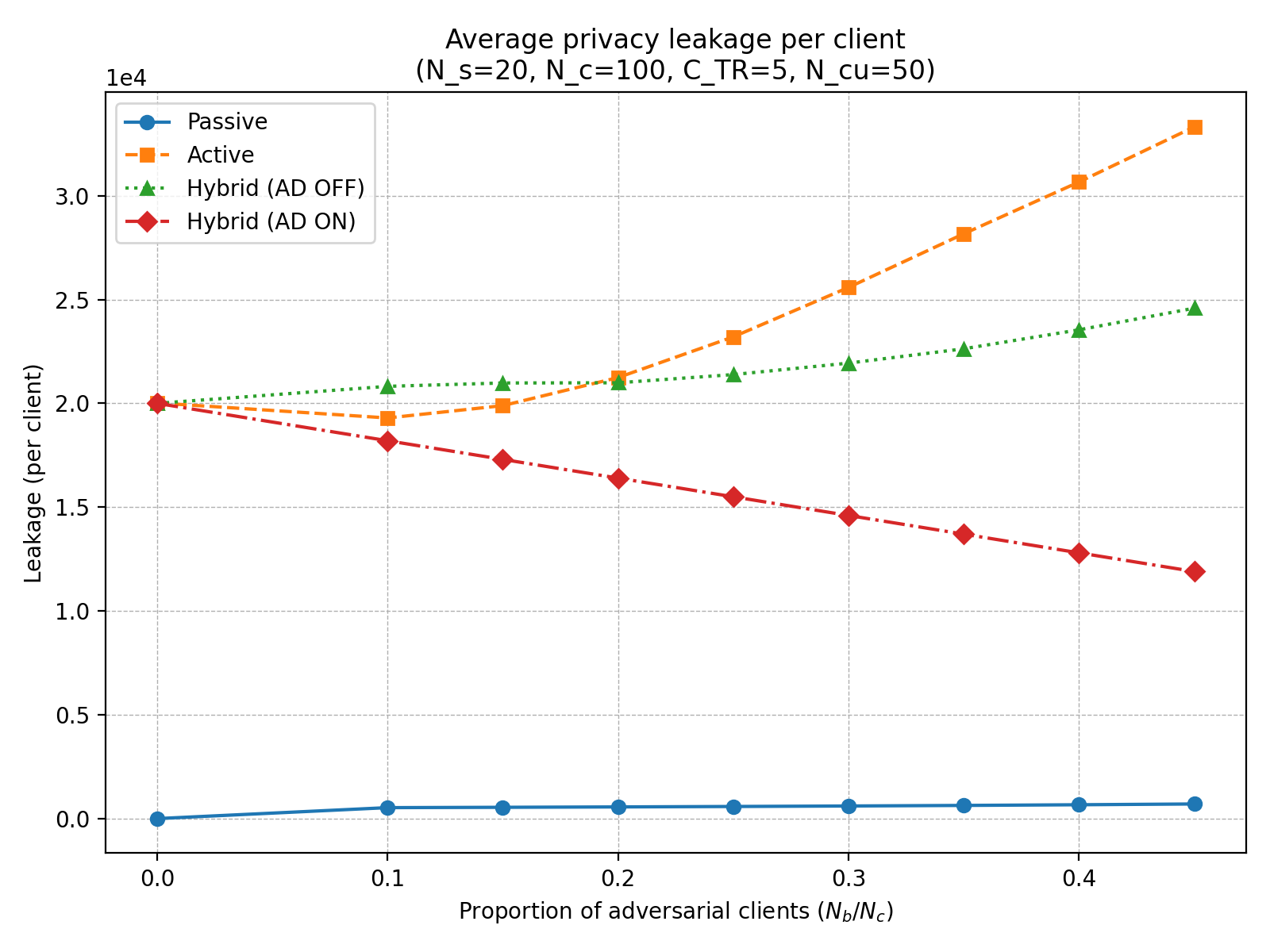}
\caption{$N_s=20$, $N_c=100$, $C_{TR}=5$, $N_{cu}=50$}

\label{leak1}

\end{subfigure}%
\hfill%
\begin{subfigure}[b]{0.48\textwidth}
\centering
\includegraphics[width=\textwidth]{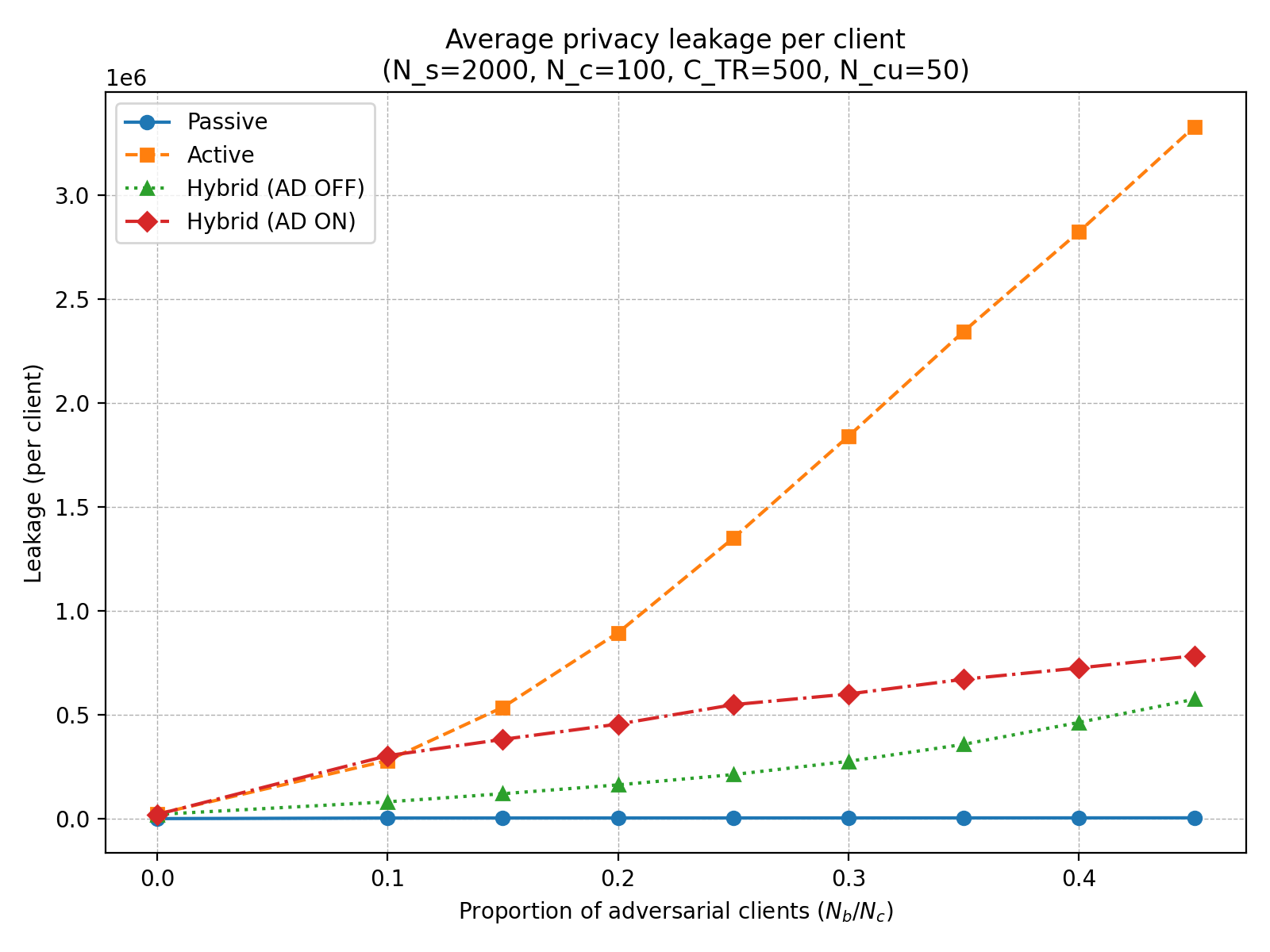}
\caption{$N_s=2000$, $N_c=100$, $C_{TR}=500$, $N_{cu}=50$}

\label{leak2}

\end{subfigure}
\vspace{0.5cm}
\begin{subfigure}[b]{0.48\textwidth}
\centering
\includegraphics[width=\textwidth]{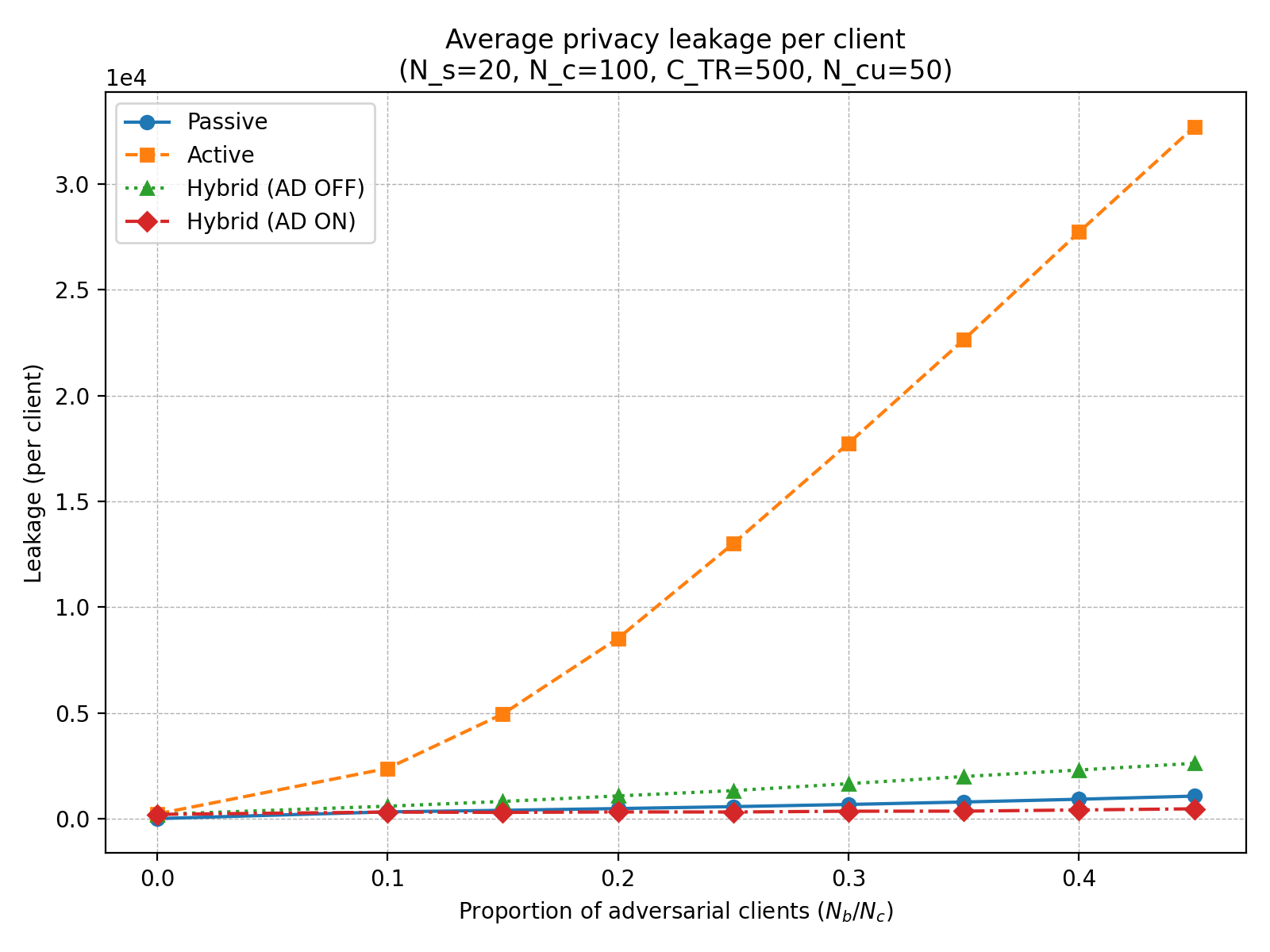}
\caption{$N_s=20$, $N_c=100$, $C_{TR}=500$, $N_{cu}=50$}

\label{leak3}

\end{subfigure}%
\hfill%
\begin{subfigure}[b]{0.48\textwidth}
\centering
\includegraphics[width=\textwidth]{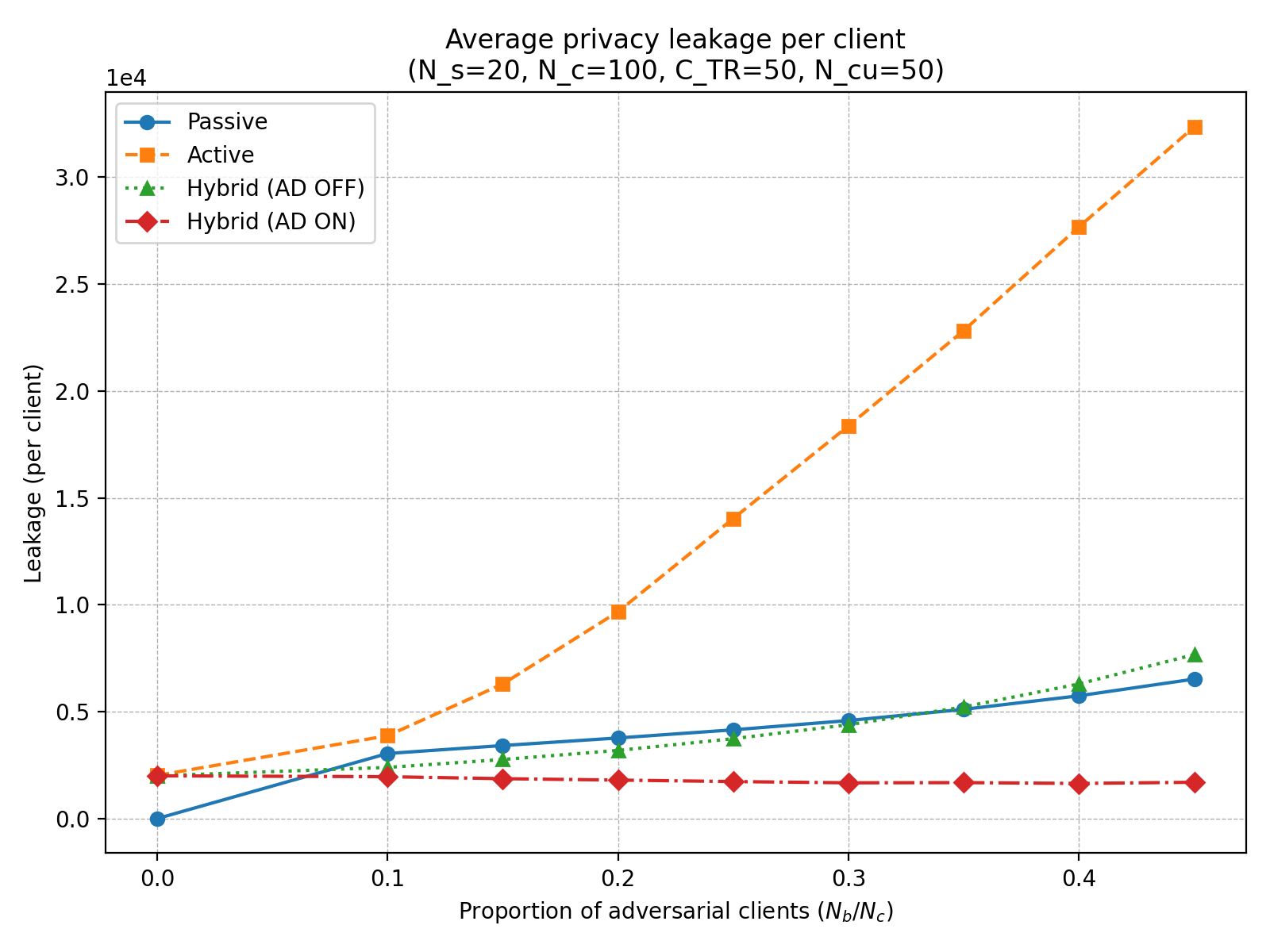}
\caption{$N_s=20$, $N_c=100$, $C_{TR}=50$, $N_{cu}=50$}

\label{leak4}

\end{subfigure}
\caption{Average privacy leakage per client comparison under different parameter settings}
\label{simres3}
\end{figure*}

We next evaluate the optional submodel-sampled pair verifier for a corrupted adjacent checkpoint transition using the simulator's corruption-density distribution and verification cost model. Table~\ref{tab:sampled_pair_verification} reports the per-event effect of replacing the full $2N_s|S|$ pair scan with sampled trials and conservative full fallback; Figs.~\ref{simres}-\ref{simres3} report end-to-end system curves under full verification.

\begin{table}[t]
\centering
\caption{Large-$N_s$ sampled-fallback pair-verification behavior for $N_s=2000$, $N_c=100$, $C_{TR}=500$, $N_{cu}=50$, and $N_a/N_c=0.45$. Communication reduction and time ratio are measured against the full pair verifier.}
\label{tab:sampled_pair_verification}
\begin{tabular}{ccccc}
\toprule
$B_s$ & $R_s$ & Fallback & Comm./leakage red. & Time ratio \\
\midrule
10 & 3 & 0.392 & 0.598 & 0.402 \\
50 & 1 & 0.277 & 0.698 & 0.302 \\
100 & 1 & 0.158 & 0.792 & 0.208 \\
100 & 3 & 0.056 & 0.882 & 0.118 \\
200 & 3 & 0.026 & 0.862 & 0.138 \\
500 & 1 & 0.029 & 0.721 & 0.279 \\
\bottomrule
\end{tabular}
\end{table}

Table~\ref{tab:sampled_pair_verification} reports the representative large-$N_s$ setting $(N_s,N_c,C_{TR},N_{cu})=(2000,100,500,50)$ with $N_a/N_c=0.45$. Under the $\lambda$-distributed corrupted transitions in this setting, the conditional mean number of newly corrupted submodels is $m=100.50$. For $B_s=100$ and $R_s=1$, the fallback rate is $0.158$ and the pair-verification communication/leakage term is reduced by $79.2\%$. Increasing the trial budget to $R_s=3$ lowers the fallback rate to $0.056$ and reduces the pair-verification term by $88.2\%$, while $B_s=200,R_s=3$ gives a lower fallback rate of $0.026$ with $86.2\%$ reduction. These values illustrate the expected trade-off: increasing $B_s$ or $R_s$ lowers fallback probability, but it also spends more sampled verification work before a hit or fallback.

The empirical probability validation also matches Eq.~\eqref{eq:pdet}. Across 440 synthetic corruption-density settings with 100,000 trials per setting, the maximum absolute error between the theoretical and empirical detection probabilities is $0.00477$, and the mean absolute error is $0.00045$. The sparse case $(N_s,m,B_s,R_s)=(2000,1,100,3)$ gives theoretical and empirical detection probability $0.143$, whereas the dense case $(2000,500,100,3)$ gives $1.000$ in both theory and simulation. Thus, sparse target-specific corruption naturally triggers more full fallbacks, while dense corruption can often be confirmed by the sampled stage.

\begin{table}[t]
\centering
\caption{CIFAR-10 sign-flip sampled-fallback integrity evaluation over seeds 1, 2, and 3. The table shows three representative rows from the 15 sampled budgets together with the full-verifier baseline. Integrity is the fraction of runs that remove all four attackers, remove no honest clients, drop all four attacker uploads, and retain all target honest updates.}
\label{tab:task_signflip_sampled_fallback}
\begin{tabular}{lccc}
\toprule
Policy & $B_s,R_s$ & Acc. & Integrity \\
\midrule
Full & 10,1 & 0.557 & 1.000 \\
Sampled-fallback & 1,2 & 0.543 & 1.000 \\
Sampled-fallback & 2,2 & 0.552 & 1.000 \\
Sampled-fallback & 6,3 & 0.559 & 1.000 \\
\bottomrule
\end{tabular}
\end{table}

Table~\ref{tab:task_signflip_sampled_fallback} evaluates sampled fallback on the CIFAR-10 sign-flip benchmark over seeds 1, 2, and 3, $B_s\in\{1,2,4,6,10\}$, and $R_s\in\{1,2,3\}$; it displays three representative sampled budgets plus the full baseline. All 15 sampled settings remove all four attackers, remove no honest client, drop all four attacker uploads, and retain all 80 target honest updates under the privacy-relaxed task-level evaluator. For each displayed sampled budget, the 13 triggered pairs comprise 10 strict-worsening attacker expulsions, two attacker expulsions decided only by the non-improvement shortcut, and one uncorroborated trigger. Table~\ref{tab:sampled_pair_verification} provides the sampled-verifier cost and fallback study.

\subsection{Average Communication Load Comparison Under Varying Adversarial Presence}
\label{subsec:communication}

We next compare the average communication load until the learning process completes, as shown in Fig.~\ref{simres2}. This metric is distinct from completion time: even when some communication can be overlapped, it still contributes to the total traffic consumed by the system. In particular, the anomaly-detection option can reduce rollback-induced time delays while still increasing the total amount of verification traffic, so the two metrics need not vary in the same direction.

In our IT-PFSL model, a normal update round costs $\alpha|S|$ download for the private target retrieval and $N_{\mathrm{serv}}N_s|S|$ upload for the symmetric update across all submodels. If a client cannot obtain a clean checkpoint within the rollback/storage constraints, the round terminates without upload and incurs the PIR download $\alpha|S|$. In the passive and hybrid mechanisms, each rollback step adds one target-submodel PIR download of size $\alpha|S|$. Verification dominates the heavy-download regime: every active verification round contributes roughly $N_s|S|$ additional download per participant, while a triggered hybrid event verifies one localized adjacent pair and contributes roughly $2N_s|S|$, in addition to periodic anchoring traffic. Under sampled verification, the sampled-stage term is $2R_sB_s|S|$ and the conservative expected cost follows Eq.~\eqref{eq:expected_sample_cost}. Figure~\ref{simres2} uses the full-verifier baseline $B_s=N_s$.

With small $C_{TR}$, periodic verification is triggered often, so active and hybrid mechanisms incur large baseline verification traffic even when $N_a=0$. As $N_a/N_c$ increases, the active mechanism's communication load rises rapidly because each detected corruption triggers a verification session in which all active clients download and verify all submodels for one or more rounds. By contrast, hybrid without anomaly detection grows more moderately because it uses rollbacks to localize the boundary and then verifies only two time rounds. When $N_s$ is very large, the normal-round symmetric upload term $N_{\mathrm{serv}}N_s|S|$ dominates the baseline traffic, but active verification still increases sharply because verify-all-submodels traffic also scales with $N_s$. Overall, passive minimizes communication by avoiding verification but sacrifices robustness and can fail under stringent storage constraints, active achieves removal but can incur prohibitive communication when $N_s$ is large, and hybrid provides a favorable middle ground by localizing corruption with cheap PIR rollbacks and limiting heavy verification to a small window.

\subsection{Average Privacy Leakage Per Client Comparison Under Varying Adversarial Presence}
\label{subsec:leakage}

We next compare the average privacy leakage per client, as shown in Fig.~\ref{simres3}. This metric captures how much submodel information is exposed to a client beyond its own private target-submodel retrieval. In our IT-PFSL setting, a normal update round uses IT-PIR for downloading the target submodel and a symmetric upload across all submodels, so it does not expose additional non-target submodel contents to a client. Therefore, the dominant sources of leakage are rollback and verification procedures.

We quantify privacy leakage as the additional model information revealed to a client beyond its intended target-submodel retrieval. Each rollback step reveals one older checkpoint of the target submodel and therefore contributes $|S|$ parameters of target-history exposure. Each periodic verification reveals all submodels of the examined round, contributing roughly $N_s|S|$ parameters per verified time round per participating client. Triggered verification behaves similarly: in the active mechanism, every verified round adds about $N_s|S|$ leaked parameters per participant, whereas the full-verifier hybrid mechanism verifies only the pair of rounds localized by rollback and therefore contributes approximately $2N_s|S|$ per participant, in addition to any periodic verification traffic. With the optional submodel-sampled pair verifier, the sampled stage exposes only $2R_sB_s|S|$ parameters before fallback, so Fig.~\ref{simres3} should be read as the conservative full-verifier leakage baseline.

Although the leakage curves closely track the communication curves, the two metrics capture different quantities. Communication load counts total traffic volume, including uploads and downloads, and it is scaled by system overhead such as IT-PIR expansion and by the number of participating honest clients. In contrast, privacy leakage quantifies what additional submodel information becomes visible to a client due to recovery and verification actions. Uploads inflate communication load but do not increase leakage because the uploader does not learn additional submodel contents by sending masked or aggregated updates; likewise, IT-PIR downloads of the intended target submodel contribute to traffic but are not counted as additional leakage.

The key for interpreting the leakage trends is the frequency of verification and the scaling of verification exposure with $N_s$. Rollback contributes a smaller term that scales with the number of rollback steps and with $|S|$ only, whereas verification contributes a much larger term that scales with $N_s|S|$ per verified time round. Overall, passive minimizes leakage by avoiding verification but sacrifices robustness, active achieves removal at the cost of the largest verification-induced exposure, and hybrid provides a favorable middle ground by localizing corruption with target-only rollbacks and restricting verification to a small number of time rounds. Anomaly detection can further reduce leakage by removing rollback-delaying adversaries before they trigger many recovery actions, though detector calibration remains deployment-specific.

\begin{remk}
\label{remk8}

Conventional Byzantine-robust FL defenses, such as robust aggregation, clustering, and reputation-based filtering, typically require a server to observe and compare individual client updates within a round. IT-PFSL instead uses symmetric communication to hide the target submodel and identity-oblivious control-plane reports. Applying conventional server-side scoring therefore requires either a privacy-relaxed comparison or a secure protocol that exposes the required cross-client statistics while retaining server-side access-pattern privacy. The rollback-based passive mechanism in \cite{Passive} is used as the directly comparable baseline under the same IT-PFSL assumptions; privacy-relaxed robust aggregation and trigger-free periodic full verification are additional comparison points for future evaluation.

\end{remk}

\section{Conclusion}
This paper studied Byzantine threats in Information-Theoretically Private Federated Submodel Learning, where symmetric access-pattern hiding amplifies a malicious upload across many submodels. The active and hybrid mechanisms address two failures of rollback-only recovery: adversarial clients remain available for repeated disruption, and storage constraints can remove the clean anchor required for completion. The design retains server-side access-pattern privacy at the private read/write layer, uses identity-oblivious control-plane reports, and quantifies the client-visible exposure introduced by rollback and verification.

The evaluation combines two complementary experimental layers. In the 10-seed sign-flip benchmark, the matched 16-honest/80-update control reaches $0.5861\pm0.0240$ clean accuracy, while no defense, active, and hybrid reach $0.1000\pm0.0000$, $0.5696\pm0.0288$, and $0.5803\pm0.0425$. With matched clean minus attacked arm as the direction, the active and hybrid paired differences are $+0.0165\pm0.0320$ and $+0.0058\pm0.0411$; both mechanisms remove all four attackers and no honest clients in every seed. The semantic-backdoor experiments produce final ASR $0.3354\pm0.0626$ for no defense, $0.7140\pm0.1488$ for storage-constrained passive, and $0.0036\pm0.0114$ for anomaly-aware hybrid at $\tau=2$ under the oracle-informed evaluator. Seed-separated calibration selects $\tau=2$, which yields evaluation TP/FP/FN/TN $=34/4/0/275$, precision $0.8947$, recall $1.0000$, FPR $0.0143$, FNR $0.0000$, accuracy $0.9872$, balanced accuracy $0.9928$, and F1 $0.9444$.

On the system level, the C simulator shows that the hybrid family offers the most favorable balance among completion time, communication overhead, and client-side temporal leakage. In the representative large-$N_s$ setting $(N_s,N_c,C_{TR},N_{cu})=(2000,100,500,50)$ with $N_a/N_c=0.45$, the hybrid mechanism with anomaly detection requires $1.023\times$ the no-adversary completion time, whereas active and passive require $1.608\times$ and $1.823\times$. At detector error rates $(p_{fp},p_{fn})=(0.10,0.20)$, hybrid completion time increases by 16.7\% relative to the ideal-detector baseline. For sampled pair verification with $N_s=2000$ and conditional mean corruption density $m=100.50$, $B_s=100,R_s=1$ reduces the communication/leakage term by $79.2\%$ with fallback rate $0.158$, while $B_s=200,R_s=3$ reduces it by $86.2\%$ with fallback rate $0.026$. In the sparse CIFAR-10 sign-flip setting, all 15 sampled budgets retain the full verifier's task-level integrity outcome.

Future work includes larger task-level studies across additional datasets; adaptive attacks against shared references; unseen-trigger and target-label sweeps; and submodel-resolved evaluations of sampled verification under semantic backdoor settings. It also includes padded or oblivious control flow, hidden-index verification via an explicit secure construction, trigger-agnostic anomaly signals, formal safety/liveness/removal analysis, and extensions to colluding adversaries. Another direction is resource-constrained joint optimization of rollback policy, sampled-verification budget $B_s$, trial budget $R_s$, full-fallback policy, and detector policies under explicit leakage and detector-reliability constraints.

\section*{Declarations}

\bmhead{Funding}
This work was supported by the National Research Foundation of Korea (NRF) grant funded by the Korea government (MSIT) (No.~RS-2023-0023952).

\bmhead{Data Availability}
The data and code that support the findings of this study are available from the corresponding author upon reasonable request.

\bmhead{Use of generative AI and AI-assisted technologies}
During the preparation of this manuscript, the author used ChatGPT for language editing and paraphrasing. The author reviewed and edited the output and takes full responsibility for the content of the manuscript.

\end{document}